\documentclass{amsart}

\usepackage{amssymb,mathtools}
\usepackage{subcaption}
\usepackage{url}
\usepackage{verbatim}
\usepackage{multicol}
\usepackage{algorithm}
\usepackage{listings}
\usepackage{algpseudocode}
\usepackage{enumitem}
\usepackage{booktabs}
\usepackage{xcolor}
\usepackage{tikz}
\usepackage{microtype}
\usepackage{tabularx}
\usetikzlibrary{positioning,calc,decorations.pathreplacing,arrows.meta}
\usetikzlibrary{arrows.meta, shapes.geometric, positioning, fit, backgrounds}

\theoremstyle{definition}

\theoremstyle{remark}

\numberwithin{equation}{section}

\lstdefinestyle{python}{
  language=Python,
  basicstyle=\ttfamily\small,
  keepspaces=true,
  keywordstyle=\color{blue},
  commentstyle=\color{gray},
  stringstyle=\color{teal},
  showstringspaces=false,
  breaklines=true,
  columns=fullflexible,
  frame=single
}

\begin{document}

\title[TomosipoDynamic for dynamic CT reconstruction]{TomosipoDynamic: A native and unifying algorithm development framework for realistic dynamic CT reconstruction}


\author{Ezgi Demircan-Tureyen}
\address{Centrum Wiskunde \& Informatica, Science Park 123, 1098 XG Amsterdam, The Netherlands}
\email{Ezgi.Demircan.Tureyen@cwi.nl}

\author{Xinyuan Wang}
\address{Centrum Wiskunde \& Informatica, Science Park 123, 1098 XG Amsterdam, The Netherlands}
\email{Xinyuan.Wang@cwi.nl}

\author{Felix Lucka}
\address{Centrum Wiskunde \& Informatica, Science Park 123, 1098 XG Amsterdam, The Netherlands}
\email{Felix.Lucka@cwi.nl}
\thanks{This work was supported by the Dutch Research Council (NWO, file number VI.Vidi.223.059)}


\keywords{Dynamic computed tomography, Time-resolved reconstruction, Open-source software, Inverse problems, Multi-GPU computing}

\date{}

\dedicatory{}

\begin{abstract}
When an object changes during a CT scan, each time frame is seen from only a few angles. Reconstruction then need strong prior knowledge, and a variety of explicit or implicitly ways to express and implement it exist. The extra time dimension makes the problem computationally demanding, so efficiency matters already at the prototyping stage. Algorithms are usually developed in separate code bases, on top of tomography software tailored to static object scans. To address these challenges, we present a two-package open-source Python framework that models the dynamic data acquisition in a native and flexible way and unifies reconstruction methods in one efficient code base. \texttt{tomosipo\_dynamic} provides a single time-aware operator that rebins the acquisition, streams it in bounded memory, and distributes it across GPUs, so realistic data sizes remain tractable in memory and time. \texttt{tsd\_algorithms} consumes this operator and provides a modular environment for developing reconstruction algorithms. It unifies them as an alternation between a prior update and a data update, resembling plug-and-play methods with a frame generator in place of the denoiser. Each update is a pluggable slot with a declared temporal scope, from which the library derives frame batching and multi-GPU execution, while it supplies the data-fidelity gradient and attachable regularizers itself. We demonstrate the framework on representative methods from three very different reconstruction paradigms, namely motion compensation, time-dependent deep image prior (TD-DIP), and video diffusion. This includes the first application of TD-DIP to experimental cone-beam CT data, which we release along with the software framework.
\end{abstract}

\maketitle

\section{Introduction}
\label{introduction}
Computed tomography (CT) visualizes an object's interior by measuring how it attenuates X-rays. Turning these measurements into a high-quality reconstruction requires a sufficient volume of data, which means collecting a large number of photons from a wide angular range around the object. When an acquisition is dose-bound (because the object cannot tolerate a high radiation dose) or time-bound (because the scan duration is restricted), the reconstruction problem becomes severely ill-posed, calling for sophisticated algorithms to compensate for the lack of data. In dynamic CT, the object evolves during the scan. This makes the acquisition fundamentally time-bound by the speed of those changes, regardless of any radiation dose constraints. When the evolution is slow, a series of volumes can be reconstructed from successive (half) rotations with minimal motion artifacts. We focus on the extreme regime in which the object changes substantially within a single rotation, so that conventional reconstructions suffer from severe blurring and motion artifacts. Upgrading hardware can accelerate the scan enough to capture these rapid changes, but such specialized equipment is impractical and prohibitively expensive for routine clinical, scientific or industrial use. Consequently, the task of making dynamic CT widely accessible is delegated from faster physical hardware to advanced reconstruction algorithms.

Designing and testing these algorithms relies heavily on flexible computational software. While the imaging community has already built a mature landscape of open-source frameworks for static tomography, adapting these tools for dynamic imaging introduces structural challenges. Unlike static frameworks that treat the dataset as a single, monolithic acquisition, dynamic CT requires reasoning about time. This involves sorting projections into temporal states and tracking their varying geometries, all to further support algorithms that can balance spatial and temporal resolution and compensate for the severe lack of data at any given instant. In addition, as the reconstruction problem is one dimension larger than the corresponding static one, high-performance computing abilities such as multi-GPU computing and adaptive memory management
are typically already required at an early algorithm development stage. Currently, implementing such a dynamic reconstruction pipeline usually requires a workaround on top of the existing software ecosystem, largely suitable for static tomography, which consists of both general-purpose inverse problem libraries \cite{ravasi2020pylops, tachella2025deepinverse} and domain-specific tomographic toolboxes \cite{van2016fast,van2015astra,hendriksen2021tomosipo,biguri2020arbitrarily,jorgensen2021core,rit2014reconstruction}.

The general inverse problem frameworks are basically built around the matrix-free operator abstraction that can be paired with a broad range of iterative solvers. Among Python libraries, \texttt{PyLops} \cite{ravasi2020pylops} offers a backend-agnostic interface for linear operators via functions that describe forward and adjoint matrix-vector or matrix-matrix products. These operators interact with the iterative solvers to tackle linear inverse problems of the form $\mathbf{A}\,\mathbf{x} = \mathbf{y}$, with $\mathbf{A}$ being a forward operator, $\mathbf{y}$ denotes the observed data, and $\mathbf{x}$ is the unknown to be recovered. \texttt{PyLops} supplies a suite of traditional iterative solvers, supporting both unconstrained and regularized formulations. \texttt{DeepInverse} \cite{tachella2025deepinverse}, on the other hand, introduces an entire PyTorch-based ecosystem for approaching imaging inverse problems with deep learning. It provides neural-network training pipelines, pre-trained denoisers that can be employed in plug-and-play fashion, pre-trained score networks, and diffusion samplers. It enables a unified treatment of both classical and learning-based reconstruction strategies. \texttt{ODL} (Operator Discretization Library) \cite{adler2017operator} is another general-purpose library for inverse problems, which encapsulates operators within a rigorous mathematical formalism, making it particularly suitable for problems where continuous-domain modeling and discretization consistency are essential. Collectively, these libraries cover a broad spectrum of optimization strategies: Krylov-subspace methods such as CGLS and LSQR, proximal first-order methods including FISTA \cite{beck2009fista}, and operator-splitting schemes such as proximal splitting, ADMM, primal-dual algorithms \cite{combettes2011proximal, boyd2011admm}.

Implementing tomographic reconstruction within the general-purpose frameworks above requires a numerical model of the CT acquisition process. This model is embodied by the projection operator (known as \textit{projector}) which encodes the scan geometry to emulate the physical propagation of X-rays through the volume. Concretely, the projector maps a discretized volume $\mathbf{x}$ to a set of line-integral measurements $\mathbf{y}$ via a forward projection, while its adjoint performs the corresponding backprojection. In practice, the above-mentioned frameworks employ the operators provided by \texttt{ASTRA-Toolbox} \cite{van2016fast, van2015astra}, a high-performance C++ library delivering GPU-accelerated projectors and back-projectors for 2D and 3D tomographic geometries. \texttt{ASTRA-Toolbox} also serves as a backend for dedicated tomographic toolboxes, of which \texttt{tomosipo} is one. \texttt{Tomosipo} \cite{hendriksen2021tomosipo} aimed at integrating GPU-accelerated \texttt{ASTRA} projectors with the Python ecosystem, for the sake of a more intuitive interface while maintaining computational efficiency. \texttt{tomosipo} is accompanied by \texttt{ts\_algorithms} \cite{hendriksen_schut_2021_tsalgorithms}, a toolbox of CT reconstruction algorithms built on its projection operators. Another noteworthy domain-specific toolbox is \texttt{TIGRE} \cite{biguri2016tigre,biguri2020arbitrarily}. Originally initiated as a standalone, GPU-accelerated MATLAB library to offer a more accessible alternative to \texttt{ASTRA-Toolbox} \cite{biguri2016tigre}, it has since been expanded into a Python package \cite{biguri2020arbitrarily}. The Reconstruction Toolkit (\texttt{RTK}) \cite{rit2014reconstruction} is a C++ toolkit for clinical cone-beam CT with CPU and GPU projectors. The Core Imaging Library (\texttt{CIL}) \cite{jorgensen2021core} wraps both \texttt{ASTRA-Toolbox} and \texttt{TIGRE} projectors and bridges the tomographic toolboxes with the general frameworks above. It takes a modular view of reconstruction, assembling a problem from interchangeable operators, data-fidelity and regularization functions, and convex optimization algorithms. \texttt{CIL} is not specifically designed for dynamic tomography, but \cite{papoutsellis2021core} presents a dynamic case study. There, time is treated as a channel dimension of the data, and the frames are coupled through spatiotemporal variational regularizers and recovered by convex optimization tools. Channels in \texttt{CIL} carry no geometry of their own, so all frames form a single array sharing one acquisition geometry. This suits slowly evolving objects observed through repeated scans, but not the regime in which the object changes within a single rotation.
 
Orchestrating the existing toolboxes to handle the temporal complexities of dynamic CT remains a cumbersome and error-prone burden for the user. This highlights the need for a software framework natively designed for dynamic tomography. Addressing this gap, we build on the intuitive, Pythonic interface of \texttt{tomosipo} \cite{hendriksen2021tomosipo} and present two open-source Python packages, \texttt{tomosipo\_dynamic} and \texttt{tsd\_algorithms}. \texttt{tomosipo\_dynamic} is a time-aware extension of \texttt{tomosipo} that models a dynamic acquisition through time-stacked volume and scan geometries, lazy streaming data containers and a block-diagonal dynamic operator, enabling memory-efficient single- and multi-GPU forward and backprojection of long sequences. The companion \texttt{tsd\_algorithms} mirrors the role of \texttt{ts\_algorithms}, but is built as a modular library. It provides a unified algorithmic skeleton for dynamic reconstruction, accompanied by three representative methods built on it. The skeleton alternates a prior update, which generates the frames, with a data update, which corrects them against the measurements. In this sense resembles plug-and-play (PnP) methods \cite{venkatakrishnan2013plug,kamilov2023plug}, with a frame generator in place of their image denoiser. A method fills in the slots it needs, typically how its frames are generated from shared and per-frame parameters and how the data update is carried back to those parameters, and declares how far in time each of its steps reaches. The skeleton supplies the rest, from the data-fidelity gradient and the parameter update to batching frames, distributing them over GPUs and coupling attached regularizers. Different paradigms thereby run under identical data handling and hardware, and can be compared or combined without rewriting the surrounding pipeline. Our intention is that users can apply the methods provided, or prototype their own, on dynamic acquisitions in which the object changes within a single rotation, where conventional reconstruction fails.

To demonstrate the flexibility, validity and performance of \texttt{tomosipo\_dynamic} and \texttt{tsd\_algorithms}, we implement three dynamic reconstruction methods from very different paradigms, each exercising different modules of the framework. First, the simultaneous affine motion-compensated image reconstruction technique (SAMCIRT) \cite{nguyen2024samcirt} models the dynamics explicitly, generating every frame from one reference volume through a low-dimensional affine motion. It shows how a shared unknown and per-frame unknowns are estimated jointly, and how explicit regularizers attach to them. Second, the time-dependent deep image prior (TD-DIP) \cite{yoo2021time} represents the sequence implicitly, through an untrained decoder network shared across frames and fed with temporally correlated latent codes. It needs no training data, and we use it to demonstrate the first application of TD-DIP to experimental cone-beam CT data. Third, the decomposed diffusion sampler (DDS)~\cite{chungdecomposed} represents diffusion-based solvers~\cite{ho2020denoising,song2021score,sohl2015deep}, which have been widely adopted for inverse imaging problems~\cite{kwonsolving,wang2024dmplug,chung2023diffusion,song2022solving,kawar2022denoising,chung2022improving} (See \cite{shi2026dm4ct} for a review and benchmark in tomography). Unlike the other two methods, it samples rather than optimizes. We pair it with a diffusion model that scores a whole video clip of frames jointly, so it shows how the framework handles a prior that couples frames. Training such a model on real dynamic data is rarely feasible, since ground truth is scarce and the memory cost is high. We therefore train it on synthetic clips and restrict DDS to time-resolved slices, leaving time-resolved volumes to future work.

\section{Dynamic Tomography}
In the standard model of tomography, the unknown volume $\mathbf{x}$ is related to the measurement data $\mathbf{y}$ through the linear system
\begin{equation}
    \mathbf{A}\,\mathbf{x} = \mathbf{y},
    \label{eq:formationmodel_frame}
\end{equation}
where $\mathbf{A}$ is the projector encoding the acquisition geometry. In dynamic CT, the object evolves over time, so the unknown becomes a sequence of states $\mathbf{x}_t$, where each state is a frame of the volume at time $t$. Each frame $\mathbf{x}_t$ is acquired from a subscan described by the projector $\mathbf{A}_t$, yielding measurements $\mathbf{y}_t$ for $t \in \{0,\dots,T-1\}$. Note that, this model assumes that the object is static within each \textit{subscan} and the subscan duration is therefore the temporal resolution limit of the model. The assumption is valid when intra-subscan motion is small compared to the spatial resolution. Shorter subscans tighten this approximation but reduce the angular coverage per frame, making each per-frame inversion more ill-posed. Stacking all $T$ frames yields the block-diagonal dynamic formation model is
\begin{equation}
    \mathcal{A}\,\mathbf{X} = \mathbf{Y},
    \label{eq:formationmodel_compact}
\end{equation}
where $\mathcal{A} \coloneqq \operatorname{diag}(\mathbf{A}_0,\dots,\mathbf{A}_{T-1})$ is block-diagonal, and
$\mathbf{X} \coloneqq \begin{bmatrix} \mathbf{x}_0^\top & \dots & \mathbf{x}_{T-1}^\top \end{bmatrix}^\top$,
$\mathbf{Y} \coloneqq \begin{bmatrix} \mathbf{y}_0^\top & \dots & \mathbf{y}_{T-1}^\top \end{bmatrix}^\top$
are the stacked volumes and measurements, respectively.

Although this forward model is separable over time, typical reconstruction techniques are not: We consider the regime in which a subscan covers only a small fraction of the angular range, so that each per-frame system $\mathbf{A}_t \mathbf{x}_t = \mathbf{y}_t$ is severely ill-posed and no purely spatial prior can compensate for the missing data. Recovering the sequence is only possible by exploiting the temporal coupling between frames, so the reconstruction problem must be treated as a joint problem. The coupling can be imposed implicitly through regularization or explicitly by restricting the solution to a constrained solution set. The latter leads to the constrained formulation
\begin{equation}
    \hat{\mathbf{X}}
    =
    \arg\min_{\mathbf{X}}
    \frac{1}{2}\bigl\|\mathcal{A}\mathbf{X}-\mathbf{Y}\bigr\|_2^2
    \quad
    \text{subject to } \mathbf{X} \in \mathcal{M},
    \label{eq:dynamic_constrained_problem}
\end{equation}
where the quadratic term is the data-fidelity term and $\mathcal{M}$ denotes the admissible set. Conceptually, $\mathcal{M}$ encodes both spatial structure within each frame and temporal structure across the sequence. When the data-fidelity term is separable over time, framewise forward and adjoint projections can be computed independently to obtain its gradient with respect to $\mathbf{X}$, while temporal coupling is handled through shared parameters, regularization, or sequence-level constraints.

A classical way to solve Eq.~\eqref{eq:dynamic_constrained_problem} is projected gradient descent, which alternates a data update, a gradient step on the data-fidelity term, with a prior update, a projection onto $\mathcal{M}$. PnP methods \cite{venkatakrishnan2013plug,sreehari2016plug,kamilov2023plug} keep this alternation but replace the projection, or more generally the proximal operator of a regularizer, with an off-the-shelf image denoiser. The methods considered below share this alternation structurally, with a map that generates the frames from a set of parameters in place of the denoiser.

In the following subsections, we describe three representative dynamic reconstruction methods: SAMCIRT \cite{nguyen2024samcirt}, TD-DIP \cite{yoo2021time}, and DDS \cite{chungdecomposed,kwonsolving}. Although they differ in how they model the admissible set $\mathcal{M}$, they share much of their algorithmic structure: operator evaluations, data-fidelity computations, and iterative prior-enforcing updates. It is this shared backbone that \texttt{tsd\_algorithms} implements efficiently, through base classes that consume \texttt{tomosipo\_dynamic} operators and can be specialized to a given reconstruction paradigm. Starting from this backbone, users can obtain an efficient implementation of their own dynamic reconstruction method with substantially reduced development time compared to implementing them from scratch.

\subsection{SAMCIRT as explicit motion modeling}
\label{sec:samcirt}
In the simultaneous affine motion-compensated image reconstruction technique (SAMCIRT) \cite{nguyen2024samcirt}, all frames are generated from a single reference image $\mathbf{x}_0$ through a family of time-varying warping operators $\{M_t(\mathbf{p}_t)\}_{t=0}^{T-1}$. The full dynamic sequence is given by
\begin{equation}
    \mathbf{X} = M(\mathbf{p})\,\mathbf{x}_0.
\end{equation}
Reconstruction jointly minimizes the data fidelity over the reference volume $\mathbf{x}_0$ and the motion parameters $\mathbf{p} \coloneqq (\mathbf{p}_0,\dots,\mathbf{p}_{T-1})$:
\begin{equation}
    \begin{split}
        \mathcal{L}_{\mathrm{SAMCIRT}}(\mathbf{x}_0, \mathbf{p})
        &\;=\; \tfrac12\bigl\|\mathcal{A}\,M(\mathbf{p})\,\mathbf{x}_0 - \mathbf{Y}\bigr\|_2^2 \\
        &\;=\; \tfrac12\sum_{t=0}^{T-1} \bigl\|\mathbf{A}_t\,M_t(\mathbf{p}_t)\,\mathbf{x}_0 - \mathbf{y}_t\bigr\|_2^2.
    \end{split}
    \label{eq:obj_mirt}
\end{equation}
The gradient of \eqref{eq:obj_mirt} follows from the chain rule as
\begin{equation}
    \begin{bmatrix}
        \nabla_{\mathbf{x}_0}\mathcal{L}_{\mathrm{SAMCIRT}} \\[4pt]
        \nabla_{\mathbf{p}}\mathcal{L}_{\mathrm{SAMCIRT}}
    \end{bmatrix}
    =
    \begin{bmatrix}
        M(\mathbf{p})^\top\,\mathcal{A}^\top\bigl(\mathcal{A}\,M(\mathbf{p})\,\mathbf{x}_0 - \mathbf{Y}\bigr) \\[4pt]
        \bigl[\nabla_{\mathbf{p}} M(\mathbf{p})\,\mathbf{x}_0\bigr]^\top\,\mathcal{A}^\top\bigl(\mathcal{A}\,M(\mathbf{p})\,\mathbf{x}_0 - \mathbf{Y}\bigr)
    \end{bmatrix}.
    \label{eq:grad_mirt}
\end{equation}

Two components of Eq.~\eqref{eq:grad_mirt} deserve particular attention, as they recur as common building blocks across the methods we consider in this work. The first is the generative map $M(\mathbf{p})\,\mathbf{x}_0$, which, in SAMCIRT, imposes a temporal prior. Its range is the admissible set $\mathcal{M}$ of Eq. \eqref{eq:dynamic_constrained_problem}, the manifold of motion-transformed copies of a single reference volume, so the constraint $\mathbf{X} \in \mathcal{M}$ is enforced by construction. Because all frames share $\mathbf{x}_0$, they are coupled across time, ruling out motion-inconsistent solutions without any explicit regularization penalty. The second is the image-space likelihood gradient,
\begin{equation}
    \nabla_{\mathbf{X}}\mathcal{L}_{\mathrm{SAMCIRT}}
    = \mathcal{A}^\top\bigl(\mathcal{A}\,\mathbf{X} - \mathbf{Y}\bigr).
    \label{eq:lik_grad_mirt}
\end{equation}

Both the likelihood gradient and its backpropagation in Eq.~\eqref{eq:grad_mirt} decompose frame by frame, since $\mathcal{A}$ acts independently on each frame and every frame is generated from the same reference $\mathbf{x}_0$. Writing $\mathbf{g}_t \coloneqq [\nabla_{\mathbf{X}}\mathcal{L}_{\mathrm{SAMCIRT}}]_t = \mathbf{A}_t^\top(\mathbf{A}_t\,\mathbf{x}_t - \mathbf{y}_t)$ for the per-frame likelihood gradient, the components of Eq.~\eqref{eq:grad_mirt} read
\begin{equation}
\nabla_{\mathbf{x}_0}\mathcal{L}_{\mathrm{SAMCIRT}} = \sum_t M_t(\mathbf{p}_t)^\top \mathbf{g}_t,
\qquad
\nabla_{\mathbf{p}_t}\mathcal{L}_{\mathrm{SAMCIRT}} = J_{\mathbf{p},t}^\top \mathbf{g}_t,
\label{eq:grads_framewise_mirt}
\end{equation}
with $J_{\mathbf{p},t} = \partial(M_t(\mathbf{p}_t)\mathbf{x}_0)/\partial \mathbf{p}_t$. The reference gradient sums the contributions of all frames, while each motion gradient depends only on its own frame.

When it comes to the updates, since $\mathbf{x}_0$ and $\mathbf{p}_t$ play different roles and have different sensitivities, the joint step is split into separate updates with their own step sizes:
\begin{equation}
\begin{aligned}
    \mathbf{x}_0^{(k+1)} &= \mathbf{x}_0^{(k)} - \gamma_x^{(k)}\, \nabla_{\mathbf{x}_0}\mathcal{L}_{\mathrm{SAMCIRT}}, \\
    \mathbf{p}_t^{(k+1)} &= \mathbf{p}_t^{(k)} - \gamma_p^{(k)}\, \nabla_{\mathbf{p}_t}\mathcal{L}_{\mathrm{SAMCIRT}}.
\end{aligned}
\label{eq:update_mirt}
\end{equation}
If the motion model decomposes into several parameters (e.g., rigid motion with rotations and translations, or non-rigid deformation with scalings, the motion update in Eq.~\eqref{eq:update_mirt} splits further into one independent gradient step per component, each with its own step size.

A gradient-based SAMCIRT solver therefore alternates implicitly between the two components identified above. Each iteration first runs the forward pass $\mathbf{x}_t^{(k)} = M_t(\mathbf{p}_t^{(k)})\,\mathbf{x}_0^{(k)}$, which enforces the generative-map prior, and then backpropagates the resulting image-space likelihood gradient $\mathbf{g}_t^{(k)}$ through the map as in Eq.~\eqref{eq:grads_framewise_mirt}, pulling both $\mathbf{x}_0$ and $\mathbf{p}_t$ toward the measurements.

\subsection{TD-DIP as implicit neural parameterization}
\label{sec:tddip}
A similar interplay holds for the time-dependent deep image prior (TD-DIP) \cite{yoo2021time}, where the frames are produced by a decoder network rather than a motion model. The sequence is $\mathbf{X} = G_W(\mathbf{Z})$, generated from a shared parameter, the network weights $W$, and a per-frame parameter, the latent codes $\mathbf{Z} = (\mathbf{z}_0,\dots,\mathbf{z}_{T-1})$. Here $G_W$ is an image decoder applied to each latent with shared weights, so $G_W(\mathbf{Z}) \coloneqq \bigl(G_W(\mathbf{z}_0),\dots,G_W(\mathbf{z}_{T-1})\bigr)$, and reconstruction minimizes the same data fidelity,
\begin{equation}
    \mathcal{L}_{\mathrm{TD-DIP}}(W, \mathbf{Z})
    = \tfrac12\bigl\|\mathcal{A}\,G_W(\mathbf{Z}) - \mathbf{Y}\bigr\|_2^2 =\;
    \tfrac12\sum_{t=0}^{T-1}
    \bigl\|\mathbf{A}_t\,G_W(\mathbf{z}_t) - \mathbf{y}_t\bigr\|_2^2.
    \label{eq:obj_TD-DIP}
\end{equation}
Its gradient has the same structure as Eq.~\eqref{eq:grad_mirt}, now with $G_W$ in place of $M(\mathbf{p})\,\mathbf{x}_0$. The two components recur. The generator $G_W$ is the generative map, but here it imposes a spatial prior rather than a temporal one as the convolutional architecture acts as a deep image prior \cite{ulyanov2018deep}, biasing each frame toward natural image structure. The second component is again the image-space likelihood gradient, with the same per-frame blocks $\mathbf{g}_t$. Backpropagating $\mathbf{g}_t$ through the generator gives
\begin{equation}
    \nabla_W\mathcal{L}_{\mathrm{TD-DIP}} = \sum_t J_{W,t}^\top\,\mathbf{g}_t,
    \qquad
    \nabla_{\mathbf{z}_t}\mathcal{L}_{\mathrm{TD-DIP}} = J_{\mathbf{z},t}^\top\,\mathbf{g}_t,
    \label{eq:grads_framewise_tddip}
\end{equation}
where $J_{W,t} = \partial G_W(\mathbf{z}_t)/\partial W$ and $J_{\mathbf{z},t} = \partial G_W(\mathbf{z}_t)/\partial\mathbf{z}_t$.The structure mirrors Eq.~\eqref{eq:grads_framewise_mirt}: $W$ accumulates the per-frame contributions as $\mathbf{x}_0$ does in SAMCIRT, while each latent gradient depends only on its own frame, as the motion gradients do.

In the original TD-DIP \cite{yoo2021time}, the latents $\mathbf{z}_t$ are fixed and and therefore, no gradients have to be computed. They impose temporal structure by tracing a low-dimensional manifold (such as straight line, circle, or helix) in latent space. In this work we showcase the straight line variant, which interpolates between two random endpoints $\mathbf{z}_{\mathrm{start}}, \mathbf{z}_{\mathrm{end}} \sim \mathcal{N}(0,\mathbf{I})$,
\begin{equation}
    \mathbf{z}_t
    = \mathbf{z}_{\mathrm{start}} + \frac{t}{T-1}\bigl(\mathbf{z}_{\mathrm{end}} - \mathbf{z}_{\mathrm{start}}\bigr),
    \qquad t=0,\dots,T-1,
\end{equation}
so that nearby frames receive nearby latents and the generated sequence varies smoothly in time.

\subsection{Diffusion model as learned prior}
\label{sec:dds}
Diffusion-based solvers reach the same update structure from a Bayesian starting point. Rather than parameterizing the frames through a hand-crafted generative map, a diffusion model represents the admissible set $\mathcal{M}$ probabilistically. It encodes a prior $p(\mathbf{X})$ whose mass concentrates on $\mathcal{M}$, implicitly through a learned score $\nabla_{\mathbf{X}^{(\tau)}} \log p^{(\tau)}(\mathbf{X}^{(\tau)})$, approximated by a noise prediction network $\epsilon_W$. Sampling from $p(\mathbf{X})$ runs a reverse denoising process over $\mathcal{T}$ \textit{diffusion steps} from $\mathbf{X}^{(\mathcal{T}-1)} \sim \mathcal{N}(0,\mathbf{I})$ to $\mathbf{X}^{(0)} \sim p(\mathbf{X})$.

For an inverse problem like tomographic reconstruction, one needs samples from the posterior $p(\mathbf{X}\mid\mathbf{Y})$. Bayes' rule decomposes the conditional score as
\begin{equation}
    \small
    \nabla_{\mathbf{X}^{(\tau)}} \log p^{(\tau)}(\mathbf{X}^{(\tau)} \mid \mathbf{Y})
    =
    \nabla_{\mathbf{X}^{(\tau)}} \log p^{(\tau)}(\mathbf{X}^{(\tau)})
    +
    \nabla_{\mathbf{X}^{(\tau)}} \log p(\mathbf{Y} \mid \mathbf{X}^{(\tau)}).
    \label{eq:conditional_score}
\end{equation}
Substituted into any reverse-time sampler (e.g., DDPM \cite{ho2020denoising}, DDIM \cite{song2021denoising}), it steers the trajectory toward reconstructions consistent with both the learned prior and the measurements $\mathbf{Y}$. The prior score is supplied by $\epsilon_W$, but the likelihood score is intractable at diffusion step $\tau$. Among the available strategies \cite{daras2024survey}, we focus on those replacing it with an explicit closed-form approximation, either a single gradient-based correction per reverse step \cite{chung2023diffusion, song2023pseudoinverse}, or Krylov subspace iterations (such as conjugate gradient -- CG) on the denoised manifold, as in the decomposed diffusion sampler (DDS) \cite{chungdecomposed}.

Given a pretrained model, the measurement-consistent reverse process fits the same solver framework as SAMCIRT and TD-DIP. The reverse steps run from $\mathcal{T}-1$ down to $0$ and map to solver iterations $k = 0,1,\ldots,K-1$; we write $\tau_k$ for the step at iteration $k$. The one distinction is that the surrogate data-fidelity term is built at the noisy state $\mathbf{X}^{(\tau_k)}$, while $\mathcal{A}$ acts on the clean sequence. Tweedie's formula~\cite{efron2011tweedie} makes it tractable by providing a closed-form clean estimate $\hat{\mathbf{X}}^{(0\mid\tau_k)}$ from the noisy state, i.e.,
\begin{equation}
    \small
    \hat{\mathbf{X}}_t^{(0\mid\tau_k)} =
    \mathbb{E}\!\left[\mathbf{X}_t^{(0)} \mid \mathbf{X}_t^{(\tau_k)}\right]
    \approx
    \frac{1}{\sqrt{\bar{\alpha}^{(\tau_k)}}}\!
    \left(
    \mathbf{X}_t^{(\tau_k)} - \sqrt{1 - \bar{\alpha}^{(\tau_k)}}\,
    \epsilon_W\!\left(\mathbf{X}_t^{(\tau_k)}, \tau_k\right)
    \right)
    \label{eq:tweedie}
\end{equation}
where $\bar{\alpha}^{(\tau_k)} = \prod_{s=1}^{\tau_k} \alpha^{(s)}$ is the cumulative product of the noise-schedule parameters. This denoiser Eq. \eqref{eq:tweedie} is the learned generative map, in other words, the diffusion counterpart of $M(\mathbf{p})\,\mathbf{x}_0$ and $G_W(\mathbf{Z})$.

The well-established diffusion posterior sampling (DPS)~\cite{chung2023diffusion} uses the per-frame Tweedie estimate as a plug-in proxy for the clean sequence, yielding the surrogate loss
\begin{equation}
    \tilde{\mathcal{L}}_{\mathrm{DPS}}^{(\tau_k)}
    :=
    \tfrac12\left\|\mathcal{A}\,\hat{\mathbf{X}}^{(0\mid\tau_k)} - \mathbf{Y}\right\|_2^2,
    \label{eq:obj_dps}
\end{equation}
and gradient
\begin{equation}
    \nabla_{\mathbf{X}^{(\tau_k)}} \tilde{\mathcal{L}}_{\mathrm{DPS}}^{(\tau_k)}
    =
    J_{\hat{\mathbf{X}}^{(0\mid\tau_k)}}^\top\,
    \mathcal{A}^\top
    \left(
        \mathcal{A}\,\hat{\mathbf{X}}^{(0\mid\tau_k)} - \mathbf{Y}
    \right),
    \label{eq:grad_dps}
\end{equation}
where $J_{\hat{\mathbf{X}}^{(0\mid\tau_k)}}$ is the Jacobian of the Tweedie map with respect to $\mathbf{X}^{(\tau_k)}$, evaluated by backpropagating through the frozen $\epsilon_W$. Setting the iterate as $\mathbf{X}^{(k)} \coloneqq \hat{\mathbf{X}}^{(0\mid\tau_k)}$ reveals the likelihood gradient in clean image space,
\begin{equation}
\nabla_{\mathbf{X}}\tilde{\mathcal{L}}_{\mathrm{DPS}}^{(\tau_k)} = \mathcal{A}^\top \left( \mathcal{A}\,\mathbf{X}^{(k)} - \mathbf{Y} \right),
    \label{eq:lik_grad_dps}
\end{equation}
and the clean-space gradient correction:
\begin{equation}
     \tilde{\mathbf{X}}^{(k)} = \mathbf{X}^{(k)} -
     \gamma^{(k)}\,\nabla_{\mathbf{X}^{(\tau_k)}} \tilde{\mathcal{L}}_{\mathrm{DPS}}^{(\tau_k)},
    \label{eq:correction_dps}
\end{equation}
followed by the diffusion update to the next noisy state,
\begin{equation}
    \mathbf{X}^{(\tau_{k+1})} = \sqrt{\bar{\alpha}^{(\tau_{k+1})}}\,
    \tilde{\mathbf{X}}^{(k)} + \tilde{\mathbf{W}}^{(\tau_k)},
    \label{eq:update_dps}
\end{equation}
with $\tilde{\mathbf{W}}^{(\tau_k)}$ the noise added at $\tau_k$ under the DDPM/DDIM \cite{ho2020denoising, song2021denoising} schedule.

DPS propagates the likelihood gradient through the Tweedie Jacobian to the noisy state, which is its main computational cost. DDS~\cite{chungdecomposed} avoids this by treating $\hat{\mathbf{X}}^{(0\mid\tau_k)}$ as the parameter to be optimized directly in clean space, using $M$ conjugate gradient (CG) steps:
\begin{equation}
    \hat{\mathbf{X}}^{(0\mid\tau_k)} \leftarrow \mathrm{CG}\!\left(\mathcal{A}^\top\mathcal{A},\,
    \mathcal{A}^\top\mathbf{Y},\, \hat{\mathbf{X}}^{(0\mid\tau_k)},\, M\right),
    \label{eq:dds}
\end{equation}
The only data this step requires is the image-space likelihood gradient in Eq.~\eqref{eq:lik_grad_dps}, which is the component shared across all three methods. Each reverse step of DDS alternates a prior update, the Tweedie denoising of Eq.~\eqref{eq:tweedie}, with a data update, the CG solve of Eq.~\eqref{eq:dds}, which structurally mirrors a PnP splitting with the pretrained diffusion model in the role of the denoiser \cite{zhu2023denoising}.

Training a joint video diffusion model over the full dynamic sequence is very challenging due to the scarcity of dynamic training data and the computational cost of inference on high-dimensional video tensors. Consequently, in current practice, diffusion-based dynamic tomography commonly applies image diffusion models frame by frame. The per-frame application recovers the structure of SAMCIRT and TD-DIP, where the clean estimate stacks as $\hat{\mathbf{X}}^{(0\mid\tau_k)} \coloneqq \bigl[\hat{\mathbf{x}}_0^{(0\mid\tau_k)},\dots,\hat{\mathbf{x}}_{T-1}^{(0\mid\tau_k)}\bigr]^\top$. Each frame is processed independently under the spatial prior $p(\mathbf{x})$ supplied by the pretrained image model, while temporal consistency is enforced through explicit heuristics. Common strategies include sharing identical noise realizations across frames \cite{kwonsolving} or correlating noise latents between adjacent frames via optical flow~\cite{daras2024warped, yeh2024diffir2vr}. Coupling frames through correlated noise is conceptually analogous to how TD-DIP enforces temporal coherence via shared network weights $W$ and latent space interpolation, as both combine a shared generative prior with explicit temporal coherence mechanisms to tie the frames together.

\subsection{A unifying framework}
\label{subsec:algoframework}
Despite their origin in different optimization and sampling paradigms, all three methods share the same iterative backbone. Each iteration produces a clean frame estimate, corrects it against the measurements, and advances the solver state. Producing the estimate plays the role of the prior update and correcting it plays the role of the data update, and in this sense the backbone resembles the alternation of PnP methods, with a frame generator in place of the denoiser. Advancing the solver state then closes the iteration. We formalize this structure below.

\begin{figure*}
    \centering
    \resizebox{\textwidth}{!}{\input{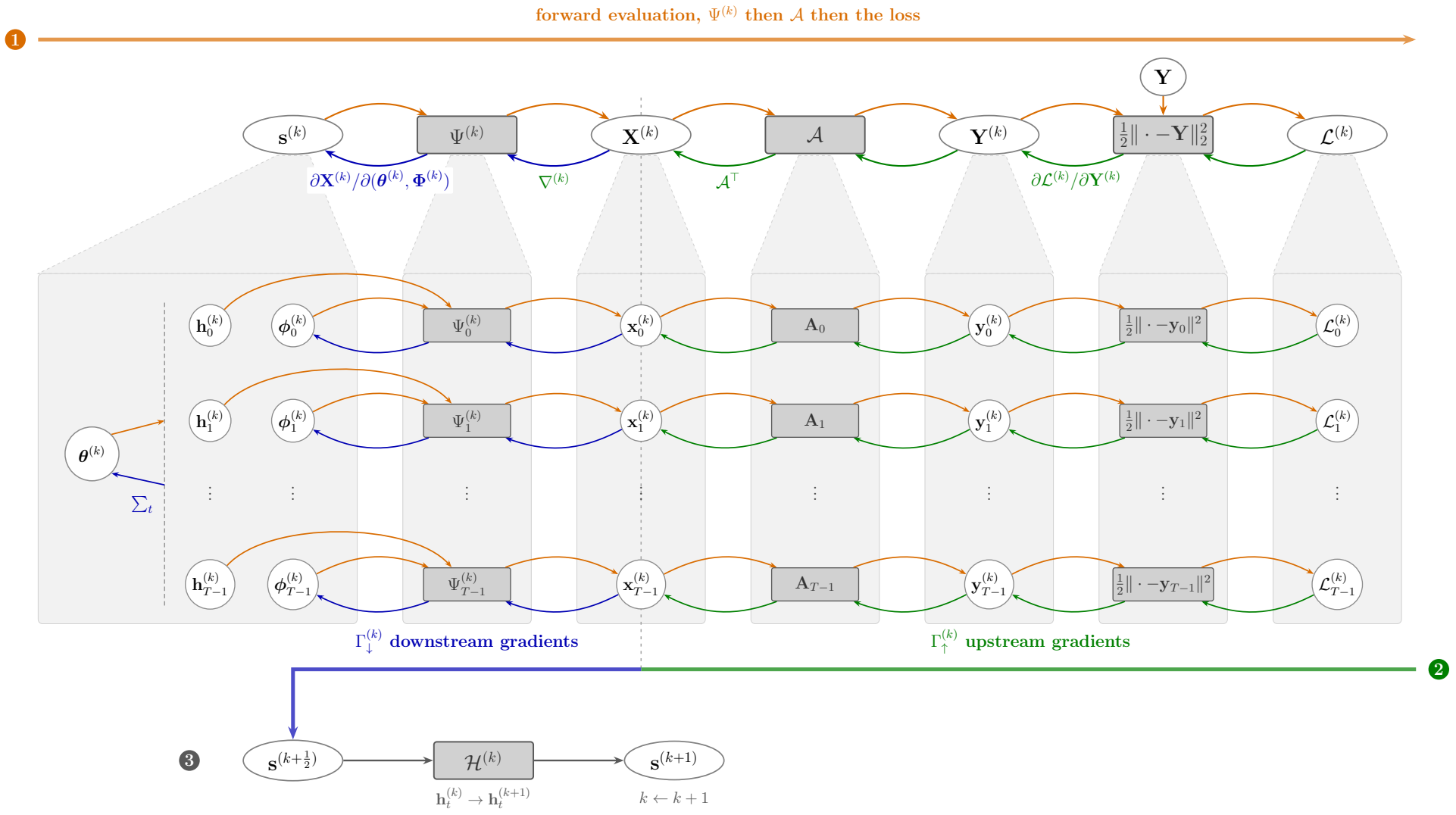}}
    \caption{One iteration of the unifying framework. The top row acts on the stacked sequence, and each component opens into a band below it showing the same component frame by frame. Orange arrows are the forward pass through $\Psi^{(k)}$ and $\mathcal{A}$. Green and blue arrows are the upstream and downstream halves of $\Gamma^{(k)}$, which meet at $\mathbf{X}^{(k)}$ and produce $\mathbf{s}^{(k+1/2)}$, advanced by $\mathcal{H}^{(k)}$ to $\mathbf{s}^{(k+1)}$. The shared $\boldsymbol{\theta}^{(k)}$ collects a gradient summed over frames, each $\boldsymbol{\phi}_t^{(k)}$ receives its own, and $\mathbf{h}_t^{(k)}$ receives none.}
    \label{fig:algorithmicframework}
\end{figure*}

The \textit{solver state} at iteration $k$ decomposes into three structurally distinct components:
\begin{equation}
    \mathbf{s}^{(k)} = \bigl(\boldsymbol{\theta}^{(k)},\, \{\boldsymbol{\phi}_t^{(k)}\}_{t=0}^{T-1},\, \{\mathbf{h}_t^{(k)}\}_{t=0}^{T-1}\bigr),
    \label{eq:state_decomp}
\end{equation}
where $\boldsymbol{\theta}^{(k)}$ collects parameters shared across all frames, $\{\boldsymbol{\phi}_t^{(k)}\}$ collects per-frame parameters updated independently, and $\{\mathbf{h}_t^{(k)}\}$ collects per-frame hidden state variables that evolve through the solver but receive no direct gradient updates. The per-method instantiation is
\begin{equation}
    \bigl(\boldsymbol{\theta}^{(k)},\,
          \boldsymbol{\phi}_t^{(k)},\,
          \mathbf{h}_t^{(k)}\bigr)
    \;=\;
    \begin{cases}
        \bigl(\mathbf{x}_0^{(k)},\;
              \mathbf{p}_t^{(k)},\;
              \varnothing\bigr)
        & \text{(SAMCIRT)},\\[4pt]
        \bigl(W^{(k)},\;
              \mathbf{z}_t^{(k)},\;
              \varnothing\bigr)
        & \text{(TD-DIP)},\\[4pt]
        \bigl(\varnothing,\;
              \hat{\mathbf{x}}_t^{(k)},\;
              \mathbf{x}_t^{(\tau_k)}\bigr)
        & \text{(DPS, DDS)}.
    \end{cases}
    \label{eq:state_instantiation}
\end{equation}

The \textit{prior map} generates the current sequence estimate from the state:
\begin{equation}
    \mathbf{X}^{(k)} = \Psi^{(k)}(\mathbf{s}^{(k)}).
    \label{eq:prior_map_dynamic}
\end{equation}
For the three methods mentioned above, the joint instances are
\begin{equation}
    \mathbf{X}^{(k)} \;=\;
    \begin{cases}
        M(\mathbf{p}^{(k)})\,\mathbf{x}_0^{(k)}
        & \text{(SAMCIRT)}, \\[4pt]
        G_{W^{(k)}}(\mathbf{Z})
        & \text{(TD-DIP)}, \\[4pt]
        \hat{\mathbf{X}}^{(0\mid\tau_k)}
        & \text{(DPS, DDS)},
    \end{cases}
    \label{eq:generate_xt}
\end{equation}
each of which happens to decompose frame by frame: SAMCIRT applies independent motion warps, TD-DIP uses the same decoder to each latent, and image-diffusion DPS/DDS the same denoiser per frame. When the prior map decomposes this way we write $[\Psi^{(k)}(\mathbf{s}^{(k)})]_t = \Psi_t^{(k)}(\mathbf{s}^{(k)})$. Coupled instances, such as a video diffusion model scoring a clip of frames jointly, fit the same abstraction. A decomposable map can still couple frames temporally through the shared parameter $\boldsymbol{\theta}^{(k)}$ (e.g., SAMCIRT's $\mathbf{x}_0^{(k)}$), through correlations among per-frame parameters $\{\boldsymbol{\phi}_t^{(k)}\}$, or through input configurations with cross-frame correlations (e.g., TD-DIP's interpolated latents $\{\mathbf{z}_t\}$, or shared noise in diffusion samplers). Coupled priors cannot be factorized this way and encode spatiotemporal structure directly within $\Psi^{(k)}$.

The \textit{data-consistency map} $\Gamma^{(k)}$ applies the data-driven update to the solver state, producing the post-update state
\begin{equation}
    \mathbf{s}^{(k+1/2)} 
    =
    \Gamma^{(k)}\!\left(
        \mathbf{X}^{(k)},\, \mathbf{Y},\, \mathcal{A},\, \mathbf{s}^{(k)},\, \mathbf{a}^{(k)}
    \right),
    \label{eq:data_map_dynamic}
\end{equation}
where $\mathbf{a}^{(k)}$ is auxiliary information from the prior map evaluation (motion Jacobians, decoder Jacobians, Tweedie Jacobians, etc.). Internally, $\Gamma^{(k)}$ Eq. \eqref{eq:data_map_dynamic} first computes the image-space likelihood gradient
\begin{equation}
    \mathbf{\nabla}^{(k)}
    \;=\;
    \mathcal{A}^\top\bigl(\mathcal{A}\,\mathbf{X}^{(k)} - \mathbf{Y}\bigr),
    \label{eq:grad_dynamic}
\end{equation}
which is the image-space gradient (i.e., upstream gradient) evaluation and is shared across all methods, with per-frame blocks $\mathbf{g}_t^{(k)} = \mathbf{A}_t^\top(\mathbf{A}_t\,\mathbf{x}_t^{(k)} - \mathbf{y}_t)$ since $\mathcal{A}$ never couples frames. It is followed by a parameter-space gradient (i.e., downstream gradient) step that routes $\mathbf{\nabla}^{(k)}$ to the relevant state component (as in Eq. \eqref{eq:grads_framewise_mirt}, \eqref{eq:grads_framewise_tddip}, and \eqref{eq:grad_dps}) and applies the update directly (as in Eq. \eqref{eq:update_mirt} and \eqref{eq:update_dps}). For SAMCIRT and TD-DIP, $\Gamma^{(k)}$ backpropagates $\mathbf{\nabla}^{(k)}$ through the prior map and applies a gradient (or Adam) step to the parameter state $(\boldsymbol{\theta}^{(k)}, \boldsymbol{\phi}_t^{(k)})$, so the data update reaches the frames only through the parameters that generate them, rather than directly as in PnP methods. For DPS, $\Gamma^{(k)}$ pulls $\mathbf{\nabla}^{(k)}$ back through the Tweedie Jacobian and applies the resulting correction to the per-frame parameter $\hat{\mathbf{x}}_t^{(k)}$. For DDS, $\Gamma^{(k)}$ has no second map to route through. It reuses $\mathcal{A}$ and $\mathcal{A}^\top$, running $M$ steps of CG on $\mathcal{A}^\top\mathcal{A}$ in clean image space to solve directly for the per-frame parameter, rather than applying a single gradient step to it. Like the prior map, $\Gamma^{(k)}$ may decompose framewise or couple across frames.

Finally, the \textit{hidden step} $\mathcal{H}^{(k)}$ advances the hidden state to complete the iteration:
\begin{equation}
    \mathbf{s}^{(k+1)} = \mathcal{H}^{(k)}\!\left(\mathbf{s}^{(k+1/2)}\right),
    \label{eq:hidden_step}
\end{equation}
acting only on $\{\mathbf{h}_t\}$ and leaving the parameter state untouched. By construction, $\mathcal{H}^{(k)}$ is data-independent. More generally, $\mathbf{h}_t$ holds whatever the solver has to remember about a frame from one iteration to the next without fitting it to the data, such as a previous iterate, a running average, or the auxiliary variable that PnP methods based on variable splitting carry between their prior and data updates \cite{venkatakrishnan2013plug}. For SAMCIRT and TD-DIP, $\mathbf{h}_t^{(k)} = \varnothing$ and $\mathcal{H}^{(k)}$ is the identity. For DPS and DDS, $\mathcal{H}^{(k)}$ advances $\mathbf{h}_t^{(k)} = \mathbf{x}_t^{(\tau_k)}$ to $\mathbf{h}_t^{(k+1)} = \mathbf{x}_t^{(\tau_{k+1})}$ via DDPM/DDIM, using the updated per-frame parameter $\boldsymbol{\phi}_t^{(k+1/2)}$ from the data step, a re-noising that classical PnP methods do not have.  Fig.~\ref{fig:algorithmicframework} summarizes one iteration as a state diagram over $\mathbf{s}^{(k)} \to \mathbf{s}^{(k+1/2)} \to \mathbf{s}^{(k+1)}$, with each transition expanded into the computational graph of the map that realizes it.

A common way to accelerate optimization schemes for such graphs is to only consider a subset of frames in each iteration. We call this subset the \textit{active set} $\mathcal{B}^{(k)} \subseteq \{0,\ldots,T-1\}$, of size $B$. It plays the role of a batch in stochastic optimization, with frames in place of training samples, and $B = T$ is the full active set. When $\Psi^{(k)}$, $\Gamma^{(k)}$, and $\mathcal{H}^{(k)}$ are all frame-decomposable, a partial active set implements stochastic batching over frames. The shared parameter gradient becomes a stochastic estimate over $\mathcal{B}^{(k)}$, and the per-frame parameters are updated only for the selected frames. Coupling constrains this choice. We call the frames that a map's output at frame $t$ depends on the \textit{reach} of the map. The reach is $\{t\}$ for a frame-decomposable map, a bounded window of neighboring frames for a locally coupled one, such as a temporal total-variation penalty or a prior that scores short clips, and the whole sequence for a globally coupled one. A map can only be evaluated on frames whose reach is available at the same time. A hidden state that follows a schedule (such as the noise level $\tau_k$ of a diffusion sampler) keeps its own position on that schedule for each frame, so a frame left out of an iteration resumes where it stopped.

The framework above describes the core data-fidelity objective. It extends naturally to incorporate additional prior knowledge through optional regularization terms,
\begin{equation}
    \mathcal{L}_{\mathrm{reg}}
    \;:=\;
    \tfrac{1}{2}\bigl\|\mathcal{A}\,\mathbf{X} - \mathbf{Y}\bigr\|_2^2
    + R_{\mathbf{X}}(\mathbf{X})
    + R_{\boldsymbol{\Phi}}(\boldsymbol{\Phi})
    + R_{\boldsymbol{\theta}}(\boldsymbol{\theta}),
    \label{eq:objective_reg}
\end{equation}
where $R_{\mathbf{X}}$ acts in image space and may be frame-decomposable, $ R_{\mathbf{X}}(\mathbf{X}) = \sum_t R_{\mathbf{x}}(\mathbf{x}_t)$, or coupled across the sequence (e.g., a temporal total-variation penalty), and $R_{\boldsymbol{\Phi}}$, $R_{\boldsymbol{\theta}}$ act in parameter space. All regularization gradients enter within $\Gamma^{(k)}$, alongside the data-driven update. Image-space gradients from $R_{\mathbf{X}}$ augment $\mathbf{\nabla}^{(k)}$ before downstream routing, while parameter-space gradients from $R_{\boldsymbol{\Phi}}$ and $R_{\boldsymbol{\theta}}$ are added directly to the corresponding parameter update step. 

The next section turns this framework into software. The state ~\eqref{eq:state_decomp} is held as a shared parameter group and a per-frame group inside the optimizer, together with whatever hidden state a method keeps. The prior map, the data-consistency map and the hidden step become overridable methods over that state. The forward operator $\mathcal{A}$ becomes an object handed to the solver. Frame coupling becomes a temporal scope declared once per map. Explicit regularizers become optional callables. A new method fills in only the callables and declarations whose defaults do not suit it.

\section{Software Framework}
\label{sec:framework}
Following the convention established by \texttt{tomosipo} and \texttt{ts\_algorithms}, our software ecosystem consists of two complementary packages: \texttt{tomosipo\_dynamic}, which extends \texttt{tomosipo} with time-aware data and operator abstractions for dynamic CT, and \texttt{tsd\_algorithms}, which implements reconstruction algorithms on top of these abstractions within the unified algorithmic framework introduced in Section~\ref{subsec:algoframework}. In the remainder of this section, we describe the two packages in turn, beginning with the data and operator layer before turning to the algorithmic layer.

\subsection{\texttt{tomosipo\_dynamic}}

The \texttt{ASTRA-Toolbox}~\cite{van2016fast} has become the computational backbone of many iterative CT reconstruction pipelines by providing GPU-accelerated projection and backprojection primitives. Composing these primitives into a Pythonic dynamic reconstruction system requires a suitable software abstraction. Streaming a plain Python list of $T$ independent \texttt{tomosipo}~\cite{hendriksen2021tomosipo} operators $(\mathbf{A}_0, \dots, \mathbf{A}_{T-1})$ would preserve the zero-copy GPU execution path of \texttt{tomosipo}, but offers no encapsulation of the dynamic system as a whole, forcing the user to manually coordinate geometry, temporal binning, per-frame operator indexing, and slicing.

\begin{figure*}
    \centering
    \resizebox{\textwidth}{!}{\begin{tikzpicture}[
    font=\small\sffamily,
    inherit/.style={
        -{Triangle[open, length=9pt, width=8pt]},
        line width=1.4pt, color=black!55
    },
    compose/.style={
        {Diamond[fill=black!60, length=10pt, width=6pt]}-,
        line width=1.4pt, color=black!55
    },
    assoc/.style={
        dashed, -{Stealth[length=7pt, width=5pt]},
        line width=1.2pt, color=black!40
    },
    tsd/.style={
        draw=violet!55!black, fill=violet!5,
        line width=1.5pt, rounded corners=6pt,
        minimum width=#1, inner sep=8pt, align=center
    },
    tsd/.default=4.8cm,
    tsext/.style={
        draw=green!50!teal!45!black,
        fill=green!6!teal!4,
        line width=1.2pt, rounded corners=6pt,
        minimum width=#1, inner sep=7pt, align=center,
        font=\small\sffamily,
        text=green!50!teal!50!black
    },
    tsext/.default=4.8cm,
    tsinner/.style={
        draw=green!50!teal!45!black,
        fill=green!6!teal!4,
        rounded corners=4pt, inner sep=4pt,
        font=\scriptsize\sffamily\itshape,
        text=green!50!teal!50!black
    },
    astrainner/.style={
        draw=orange!55!brown!50!black, fill=orange!6!yellow!4,
        rounded corners=4pt, inner sep=4pt,
        font=\scriptsize\sffamily\itshape,
        text=orange!55!brown!55!black
    }
]

\begin{pgfonlayer}{background}
    \draw[draw=black!15, fill=violet!2, rounded corners=10pt, line width=1pt]
        (-9.6, -8.0) rectangle (10.8, 3.0);
\end{pgfonlayer}

\node[tsd=3.8cm]
    (DO) at (0, 0) {\texttt{DynamicOperator}};
\node[tsd=5.8cm]
    (DBO) at (0, -3.2) {\texttt{DynamicBackprojectionOperator}};
\node[tsd=4.4cm] (TO) at (-6.4, 0) {
    \texttt{TomosipoOperator}\\[0.22cm]
    \tikz \node[tsinner] {\textit{tomosipo.Operator}};
};
\node[tsd=4.6cm] (TSVG) at (6.8, 1.8) {
    \texttt{TimeStackedVolumeGeometry}\\[0.22cm]
    \tikz \node[astrainner] {\textit{astra.projector.volume\_geometry}};
};
\node[tsd=4.6cm] (SG) at (6.8, -1.8) {
    \texttt{ScanGeometry}\\[0.22cm]
    \tikz \node[astrainner] {\textit{astra.projector.proj\_geom}};
};
\node[tsd=4.4cm] (DD) at (6.8, -4.5) {\texttt{DynamicData}};
\node[tsd=4.4cm] (DL) at (-6.4, -4.5) {\texttt{DynamicLink}};
\node[tsext=4.4cm] (TSL) at (-6.4, -2.2) {\texttt{tomosipo.Link}};

\draw[compose] (DO.west) -- (TO.east);
\draw[compose] ([yshift=3pt]DO.east) -| (TSVG.south);
\draw[compose] ([yshift=-3pt]DO.east) -| (SG.north);
\draw[inherit] (DBO.north) -- (DO.south);
\draw[assoc] ([yshift=-7pt]DO.south) -- ++(0,-1.0) -- ++(-3.5,0) |- (DL.east);
\draw[assoc] (DD.north) |- (SG.south);
\draw[assoc] (DD.east) -- ++(1.0,0) |- (TSVG.east);
\draw[inherit] (DL.north) -- (TSL.south);

\begin{scope}[shift={(2.5, -6.8)}, font=\scriptsize\sffamily]
    \node[draw=violet!55!black, fill=violet!5, rounded corners=3pt,
          minimum width=0.52cm, minimum height=0.40cm] at (0.28,  0.90) {};
    \node[anchor=west] at (0.62,  0.90) {\texttt{tomosipo\_dynamic}};
    \node[draw=green!50!teal!45!black, fill=green!6!teal!4, rounded corners=3pt,
          minimum width=0.52cm, minimum height=0.40cm] at (0.28,  0.27) {};
    \node[anchor=west] at (0.62,  0.27) {\texttt{tomosipo}};
    \node[draw=orange!55!brown!50!black, fill=orange!6!yellow!4, rounded corners=3pt,
          minimum width=0.52cm, minimum height=0.40cm] at (0.28, -0.36) {};
    \node[anchor=west] at (0.62, -0.36) {\texttt{ASTRA-toolbox}};
    \draw[inherit] (4.6,  0.90) -- ++(1.4,0);
    \node[anchor=west] at (6.2,  0.90) {inheritance};
    \draw[compose] (4.6,  0.27) -- ++(1.4,0);
    \node[anchor=west] at (6.2,  0.27) {composition};
    \draw[assoc]   (4.6, -0.36) -- ++(1.4,0);
    \node[anchor=west] at (6.2, -0.36) {association};
\end{scope}

\end{tikzpicture}}
    \caption{API architecture of \texttt{tomosipo\_dynamic}}
    \label{fig:tsdAPI}
\end{figure*}

To address this, we introduce \texttt{tomosipo\_dynamic}, a time-aware extension of \texttt{tomosipo} that wraps the full dynamic acquisition into a single coherent abstraction. Where \texttt{tomosipo} represents a static CT system as a pair of a \texttt{VolumeGeometry} and a projection geometry (\texttt{ParallelGeometry} or \texttt{ConeGeometry}) assembled into a matrix-free \texttt{Operator} via \texttt{ts.operator}, \texttt{tomosipo\_dynamic} extends this structure to the time-varying case. The library's central abstraction is the \texttt{DynamicOperator} class, which encapsulates the full time-series as a single object with the following syntax: forward projection $\mathcal{A} (\mathbf{X})$, adjoint $\mathcal{A}^\top(\mathbf{Y})$, single-frame indexing $\mathcal{A}[t]$, temporal slicing $\mathcal{A}[i:j]$, and temporal binning. Internally, it preserves the zero-copy GPU execution path of \texttt{tomosipo}, so the per-frame compute cost matches the naive streamed approach while the device memory footprint stays bounded by a small constant number of frames. When multiple GPUs are available, \texttt{DynamicOperator} accepts a \texttt{devices} argument that partitions frames across devices and processes them concurrently. Fig.~\ref{fig:tsdAPI} gives a bird's-eye view of the \texttt{tomosipo\_dynamic} API, with the components described in detail below.

\subsubsection{\texttt{TimeStackedVolumeGeometry}}
The \texttt{TimeStackedVolumeGeometry} is a straightforward extension of \texttt{tomosipo.VolumeGeometry} to the dynamic setting. It simply shares one base \texttt{VolumeGeometry} across \texttt{num\_bins} time bins, encoding the assumption that the reconstruction grid stays fixed while only its contents evolve in time. Integer indexing returns the static \texttt{VolumeGeometry} for a bin and slice indexing returns a shorter \texttt{TimeStackedVolumeGeometry} object. 

\subsubsection{\texttt{ScanGeometry}}
\texttt{ScanGeometry} encapsulates the time-varying acquisition geometry. The \texttt{scan} constructor accepts the standard parameters of a CT acquisition: source positions as rotation angles, the number of views, the angular increment between consecutive views, the beam geometry (parallel or cone beam), and the flat panel detector shape and size. A view is one firing round of all declared sources. With multiple sources, every view fires all of them onto a detector of the same shape, either simultaneously or staggered in firing time from source to source. Simultaneous firing describes dual-source scanners, and staggered firing describes switched source arrays. All case studies below use a single source, so there a view is one projection. \texttt{ScanGeometry} tracks the source and firing time of every projection, derives the rotation angle of each projection along the orbit, and stores these angles in the vector geometry format that \texttt{ASTRA-Toolbox} requires. The \texttt{scan\_vec} constructor accepts raw projection vectors directly, for instance those derived from the calibration of a real scan setting.

Temporal binning is the process of partitioning the projection stream into time frames, where each frame collects the projections acquired over a short interval to form the subscan projector $\mathbf{A}_t$ in Eq.~\eqref{eq:formationmodel_frame}. Within the framework, this task is handled by the \texttt{rebin} method, whose bin size $b$ is the number of views per frame. While \texttt{rebin} processes views in contiguous blocks by default, an interleaved round-robin mode is also available. As mentioned earlier, finer binning improves temporal resolution but leaves fewer views and less angular coverage per frame. Every projection keeps its position in the acquisition and each rebinning starts again from the acquisition order, so the same scan can be rebinned repeatedly, at any temporal resolution. The \texttt{unbin} method returns to one view per frame, and \texttt{num\_bins} reports the number of frames under the current binning.

Every view carries an acquisition time, given by a start time and a uniform spacing or by explicit per-view timestamps, so each rebinning re-derives the frame times and \texttt{time\_to\_index} finds the frame that contains a given time. Integer indexing returns the \texttt{tomosipo} projection geometry of a single frame, and slice indexing a \texttt{ScanGeometry} over a contiguous range of frames.

\subsubsection{\texttt{DynamicOperator}}
\label{subsec:dynop}
The \texttt{DynamicOperator} stands as the central abstraction of \texttt{tomosipo\_dynamic}. It realizes the block-diagonal operator $\mathcal{A}$ of Eq.~\eqref{eq:formationmodel_compact}, and \texttt{dynamicoperator} builds one from a volume geometry and a scan geometry. The call $A(X)$ forward projects a stacked volume to its projections, and the adjoint $A.T(Y)$ backprojects. Integer indexing $A[t]$ returns the projection operator of a single frame, and slice indexing $A[i:j]$ returns a sub-operator over a contiguous range of frames. Calling \texttt{rebin} on the operator rebins its scan geometry in place and rebuilds the per-frame projectors. The operator accepts either a materialized stacked array or a streaming \texttt{DynamicData} sequence, and the form of the result follows the form of the input. A materialized array of projections may also be the raw projection stream, which the operator groups into frames by the current binning. Measurements kept this way, as an array or in a \texttt{DynamicData} (see below), follow every rebinning, so a single \texttt{rebin} call on the operator changes the temporal resolution of the operator and of its data alike. A \texttt{DynamicData} input yields a \texttt{DynamicData} output, a preallocated buffer is filled in place, and a user-supplied \texttt{callback} receives the output frame by frame so the full result need never be held in memory at once.

Passing several GPUs to the \texttt{devices} argument distributes the sequence across them automatically. The operator keeps track of the device that holds each frame. Frames are assigned in round-robin order by default, which works when frames are independent. A solver can override this assignment if it requires coupling adjacent frames (Section~\ref{subsec:tsd_multigpu}).The framework balances the load by having persistent worker threads draw frames from a shared queue. To eliminate stalling, workers overlap memory transfers with computation, by copying the next frame in and the previous result out while actively projecting the current one. This distribution is a layer above the projector. Every frame is still projected through the same \texttt{tomosipo} call to \texttt{ASTRA-Toolbox} as a static volume, on a single device, so the operator adds scheduling and transfers around the projection but no computation of its own. It is also complementary to the native multi-GPU support of \texttt{ASTRA-Toolbox} 2.5.0, which splits a single frame across devices rather than distributing frames, and which we do not combine with it here.

On each device, memory use adapts to the frame size instead of being fixed in advance. When a frame and its result fit twice into device memory they are double buffered, when they fit once they are staged serially through the same buffers, and a frame that exceeds device memory is tiled by the backend and streamed through it. Sequences of any length and frames larger than device memory therefore reach the devices through one uniform interface:

{\footnotesize\ttfamily
\begin{verbatim}
A = dynamicoperator(volume_geometry, scan_geometry,
                    devices=[0, 1, 2, 3])
Y = A(X)      # forward projection
X = A.T(Y)    # backprojection
\end{verbatim}
}

\subsubsection{\texttt{DynamicData}}
\texttt{DynamicData} is an optional container for a sequence of frames, either volumes over a \texttt{TimeStackedVolumeGeometry} or sinograms over a \texttt{ScanGeometry}, that can hand out one frame at a time. It operates in one of two modes. In materialized mode a pre-existing array is split into per-frame slices along its first axis and held in a list, while a scalar expands lazily into one shared frame the first time it is requested rather than being held once per frame. Over a \texttt{ScanGeometry}, the materialized array may also be the raw projection stream, from which each frame gathers its projections through the current binning, so the container follows every \texttt{rebin} of that geometry. In streaming mode a callable \texttt{frame\_fn(t)} produces frame $t$ on demand and nothing is cached. Indexing \texttt{y[t]} and \texttt{frame\_at(t)} return a single frame. The \texttt{materialize} method gathers every frame into one stacked array or tensor, optionally on a target device.

A \texttt{DynamicData} appears on both sides of the framework, as the measured data $\mathbf{Y}$ a solver consumes and as the reconstructed sequence $\mathbf{X}$ it produces. On the input side, a \texttt{frame\_fn} may read a projection stream from disk one frame at a time or expose a slice of an existing in-memory sinogram, so that the acquisition is never duplicated in memory. On the output side, a solver returns its reconstruction the same way, since each frame is generated by a rule, such as warping a reference volume or evaluating a network.

\subsubsection{Implementation with \texttt{tomosipo\_dynamic}}
Fig.~\ref{fig:code_comparison} showcases forward projecting and then backprojecting a sequence of $T$ frames, each formed from $b$ consecutive views, in both \texttt{tomosipo} and \texttt{tomosipo\_dynamic}. All three listings share a user-supplied \texttt{load\_frame(t)} that returns frame $t$ on demand, for instance by reading it from disk.

With plain \texttt{tomosipo} the acquisition is first laid out as a list of $T$ per-frame operators (Listing~\ref{lst:ts_setup}). The reconstruction then takes one of two forms. Listing~\ref{lst:ts_naive} holds every operator, sinogram, and volume in memory at once, so its footprint grows with the sequence length. On the GPU this is fast but bound to run out of device memory. On the host it holds out longer, but pays a transfer cost on every projection. Listing~\ref{lst:ts_loop} streams through one device instead, which bounds memory to a single frame. The transfers now block instead of overlapping with compute, the loop is tied to one GPU, and a frame larger than device memory cannot be handled at all, since \texttt{ASTRA-Toolbox} only splits an oversized volume into tiles when the data sits on the host. Lifting any of these limits means rewriting the loop by hand. So does simply changing the temporal resolution of the acquisition. The amount of code grows with every device and every new requirement, while the underlying task stays the same $T$ projections and backprojections.

Listing~\ref{lst:tsd_movie} expresses the acquisition as a single \texttt{ScanGeometry}, rebinned from the $T\!\cdot\!b$ views into $T$ frames of $b$, paired with one \texttt{DynamicOperator}. Forward and backprojection reduce to the calls \texttt{A(X)} and \texttt{A.T(Y)}. Wrapping \texttt{load\_frame} in a \texttt{DynamicData} makes the sequence lazy, so the operator pulls one input frame at a time and the full input movie is never held at once. A plain stacked array may be passed instead when the movie fits. A frame that fits on the device is still projected on the zero-copy path, and an oversized frame falls back to the tiled (host-resident) path on its own, so the residency dilemma of Listing~\ref{lst:ts_naive} disappears. The \texttt{devices} argument spreads the frames across GPUs with no change to the surrounding code, and a different temporal binning of the same scan is a single further \texttt{rebin} call. What Listing~\ref{lst:ts_loop} would otherwise require by hand (e.g., pinned staging buffers, a worker thread per device, a per-frame fallback to the host path) becomes one argument and one call. The multi-GPU scaling is quantified in Section~\ref{sec:casestudies}.

\begin{figure*}[t]
\centering
\begin{minipage}{\textwidth}
\begin{lstlisting}[style=python,
                   basicstyle=\ttfamily\footnotesize,
                   caption={\texttt{tomosipo}, one projection operator per frame},
                   label={lst:ts_setup}]
angles = np.linspace(0, 2*np.pi, T*b, endpoint=False)
vg     = ts.volume(shape=vol_shape)
A_list = [ts.operator(vg,
                      ts.parallel(angles=angles[t*b:(t+1)*b],
                                  shape=det_shape))
          for t in range(T)]
\end{lstlisting}
\end{minipage}

\begin{minipage}[t!]{0.47\textwidth}
\begin{lstlisting}[style=python,
                   basicstyle=\ttfamily\footnotesize,
                   caption={holding every frame},
                   label={lst:ts_naive}]
Y = [A_list[t](load_frame(t))
     for t in range(T)]
X_rec = np.zeros((T, *vol_shape),
                 np.float32)  # or torch.zeros on GPU
for t in range(T):
    X_rec[t] = A_list[t].T(Y[t])
\end{lstlisting}
\end{minipage}
\hfill
\begin{minipage}[t!]{0.49\textwidth}
\begin{lstlisting}[style=python,
                   basicstyle=\ttfamily\footnotesize,
                   caption={streamed by hand},
                   label={lst:ts_loop}]
X_rec = np.lib.format.open_memmap(
    "X_rec.npy", mode="w+",
    dtype=np.float32,
    shape=(T, *vol_shape))
for t in range(T):
    x_t = torch.as_tensor(load_frame(t),
                          device=dev)
    y_t = A_list[t](x_t)
    X_rec[t] = A_list[t].T(y_t).cpu()
    del x_t, y_t
\end{lstlisting}
\end{minipage}

\begin{minipage}{\textwidth}
\begin{lstlisting}[style=python,
                   basicstyle=\ttfamily\footnotesize,
                   caption={\texttt{tomosipo\_dynamic}, the whole task},
                   label={lst:tsd_movie}]
# the whole acquisition as one geometry and one operator
sg = tsd.scan(num_views=T * b,
              angular_increment=2*np.pi / (T*b),
              pg_type='parallel',
              det_shape=det_shape)
sg.rebin(b)
tsvg = tsd.time_stacked_volume(num_bins=T, shape=vol_shape)
A    = tsd.dynamicoperator(tsvg, sg, devices=[0, 1, 2, 3])

# forward project, then reconstruct every frame
X     = tsd.dynamic_data(tsvg, frame_fn=load_frame)
Y     = A(X)                  # X is read one frame at a time
X_rec = A.T(Y)
\end{lstlisting}
\end{minipage}
\caption{Forward projecting and backprojecting a $T$-frame movie, $b$ views per frame. With plain \texttt{tomosipo} the per-frame operators of Listing~\ref{lst:ts_setup} feed one of two backprojections, either Listing~\ref{lst:ts_naive} or Listing~\ref{lst:ts_loop}, while \texttt{tomosipo\_dynamic} covers the whole task in Listing~\ref{lst:tsd_movie}. The shared \texttt{load\_frame(t)} returns frame $t$ on demand.}
\label{fig:code_comparison}
\end{figure*}

\subsection{\texttt{tsd\_algorithms}}
The implementation is organized around three abstract base classes, \texttt{TSDAlgorithm}, \texttt{TSDOptimizer}, and \texttt{TSDRegularizer}, described below together with the multi-GPU engine that all three share. Every reconstruction method is driven by a YAML config file. A small set of fields are understood by the framework itself, each with a documented default, and everything else belongs to the specific method's own architecture and hyperparameters.

\begin{figure*}
    \centering
    \resizebox{\textwidth}{!}{\begin{tikzpicture}[
    font=\small\sffamily,
    inherit/.style={
        -{Triangle[open, length=9pt, width=8pt]},
        line width=1.4pt, color=black!55
    },
    compose/.style={
        {Diamond[fill=black!60, length=10pt, width=6pt]}-,
        line width=1.4pt, color=black!55
    },
    assoc/.style={
        dashed, -{Stealth[length=7pt, width=5pt]},
        line width=1.2pt, color=black!40
    },
    tsd/.style={
        draw=violet!55!black, fill=violet!5,
        line width=1.5pt, rounded corners=6pt,
        minimum width=#1, inner sep=8pt, align=center
    },
    tsd/.default=4.8cm,
    tsext/.style={
        draw=green!50!teal!45!black,
        fill=green!6!teal!4,
        line width=1.2pt, rounded corners=6pt,
        minimum width=#1, inner sep=7pt, align=center,
        font=\small\sffamily,
        text=green!50!teal!50!black
    },
    tsext/.default=4.8cm
]
\newcommand{\examples}[2]{%
    \parbox{#1}{\centering\scriptsize\sffamily\itshape\color{violet!55!black}#2}%
}

\begin{pgfonlayer}{background}
    \draw[draw=black!15, fill=violet!2, rounded corners=10pt, line width=1pt]
        (-9.8, -5.2) rectangle (9.8, 4.2);
\end{pgfonlayer}

\node[tsd=4.6cm] (TA) at (0, 1.2) {
    \texttt{TSDAlgorithm}\\[0.05cm]
    {\color{violet!45!black}\rule{3.8cm}{0.4pt}}\\[0.08cm]
    \examples{4.0cm}{MIRTAlgorithm, TDDIPAlgorithm, DDSAlgorithm, \ldots}
};
\node[tsd=4.0cm] (MGM) at (0, -2.6) {\texttt{MultiGPUEngine}};
\node[tsd=4.8cm] (TO) at (-6.8, 3.0) {
    \texttt{TSDOptimizer}\\[0.05cm]
    {\color{violet!45!black}\rule{3.6cm}{0.4pt}}\\[0.08cm]
    \examples{4.2cm}{GDOptimizer, AdamOptimizer, CGOptimizer}
};
\node[tsd=4.8cm] (TP) at (-6.8, -0.8) {
    \texttt{TSDRegularizer}\\[0.05cm]
    {\color{violet!45!black}\rule{3.6cm}{0.4pt}}\\[0.08cm]
    \examples{4.2cm}{ImageSpaceRegularizer, VariantParamRegularizer, InvariantParamRegularizer}
};
\node[tsext=4.4cm] (DO) at (6.8, 3.0) {\texttt{DynamicOperator}};
\node[tsext=4.4cm] (DD) at (6.8, -0.8) {\texttt{DynamicData}};

\draw[inherit] (TA.south) -- (MGM.north);
\draw[compose] ([yshift=8pt]TA.west) -| (TO.south);
\draw[compose] ([yshift=-8pt]TA.west) -| (TP.north);
\draw[compose] ([yshift=8pt]TA.east) -| (DO.south);
\draw[assoc]   ([yshift=-8pt]TA.east) -| (DD.north);

\begin{scope}[shift={(-9.4, -3.9)}, font=\scriptsize\sffamily]
    \node[draw=violet!55!black, fill=violet!5, rounded corners=3pt,
          minimum width=0.52cm, minimum height=0.40cm] at (0.28,  0.90) {};
    \node[anchor=west] at (0.62,  0.90) {\texttt{tsd\_algorithms}};
    \node[draw=green!50!teal!45!black, fill=green!6!teal!4, rounded corners=3pt,
          minimum width=0.52cm, minimum height=0.40cm] at (0.28,  0.27) {};
    \node[anchor=west] at (0.62,  0.27) {\texttt{tomosipo\_dynamic}};
    \draw[inherit] (4.2,  0.90) -- ++(1.4,0);
    \node[anchor=west] at (5.8,  0.90) {inheritance};
    \draw[compose] (4.2,  0.27) -- ++(1.4,0);
    \node[anchor=west] at (5.8,  0.27) {composition};
    \draw[assoc]   (4.2, -0.36) -- ++(1.4,0);
    \node[anchor=west] at (5.8, -0.36) {association};
\end{scope}

\end{tikzpicture}}
    \caption{API architecture of \texttt{tsd\_algorithms}}
    \label{fig:tsdalsoAPI}
\end{figure*}

\subsubsection{\texttt{TSDAlgorithm}}
\texttt{TSDAlgorithm} is the base class every reconstruction method in \texttt{tsd\_algorithms} subclasses. It runs the outer iteration loop, which picks an active set of frames, applies $\Psi^{(k)}$, $\Gamma^{(k)}$ and $\mathcal{H}^{(k)}$ in turn, and advances the solver state of Eq.~\eqref{eq:state_decomp}. A new reconstruction method only has to fill in the parts of that loop that are specific to it, and gets active-set selection, upstream gradients, and multi-GPU execution for free from the shared backbone.

The three maps of Eqs.~\eqref{eq:prior_map_dynamic}, \eqref{eq:data_map_dynamic} and \eqref{eq:hidden_step} appear as the callables \texttt{prior\_map}, \texttt{data\_consistency\_map}, and \texttt{hidden\_step}, which are what a new method overrides. Their defaults already constitute a working solver. The prior map defaults to the identity, so the per-frame parameter is the frame itself and the backbone reduces to plain per-frame reconstruction under no generative prior. The data-consistency map subdivides into \texttt{upstream\_grads}, the shared image-space likelihood gradient of Eq.~\eqref{eq:grad_dynamic}, and \texttt{downstream\_grads}, which routes it to the state component the method actually updates. A running solver can also change its temporal resolution through its own \texttt{rebin}, which rebins the operator and carries every per-frame parameter in the optimizer over to the new frames by linear interpolation at their center times, while the measurements follow on their own. This applies to methods whose maps are framewise, that carry no hidden state, and that keep their per-frame state in the optimizer, as SAMCIRT does with its motion parameters. Possible uses are coarse-to-fine binning schedules, such as estimating the motion from a few long frames first and refining them during the run.

Each of the three maps declares its reach through a \texttt{temporal\_scope}, which is framewise, windowed, or global. Together with the settings in Table~\ref{tab:frame-selection}, it decides which frames an iteration touches, at two levels. The first level selects the active set $\mathcal{B}^{(k)}$ of Sec.~\ref{subsec:algoframework}, of size $B$. \texttt{frame\_sampling} draws it either at random with replacement, as in stochastic gradient descent, or as a shuffled or ordered sweep that visits every frame once. A windowed map needs the neighbors of each frame at hand and forces ordered sampling, and a global map takes every frame in every iteration. The second level splits the active set of a windowed map into contiguous blocks of \texttt{temporal\_chunk\_size} frames, each extended by \texttt{temporal\_radius} neighbors on either side. For a temporal smoothness penalty the radius follows the penalty's stencil and the block size is a free memory setting, while for a learned prior that represents clips of fixed length the block size is the clip length and the radius is zero. The multi-GPU engine hands out frames along the same lines (see below).         

\begin{table}[t]
\centering
\footnotesize
\begin{tabularx}{\textwidth}{@{}l
    >{\raggedright\arraybackslash}p{3.2cm}
    >{\raggedright\arraybackslash}X@{}}
\toprule
Declaration or setting & Values & Decides \\
\midrule
\texttt{*\_temporal\_scope} & framewise, windowed, global & how far each map reaches, hence sampling and device split \\
\texttt{active\_set\_size} & $B \le T$ & frames per iteration, $B = T$ is the full active set \\
\texttt{frame\_sampling} & random, shuffled, ordered & how the active set is drawn, unless a scope forces it \\
\midrule
\texttt{temporal\_chunk\_size} & $C \ge 1$ & frames a windowed map evaluates together \\
\texttt{temporal\_radius} & $R \ge 0$ & neighbors each block needs on either side \\
\bottomrule
\end{tabularx}
\caption{Declarations and settings that decide which frames an iteration touches. The upper group selects the active set, and the lower group splits it into blocks for a windowed map. A method declares the scopes as class attributes. The other four are config fields with documented defaults, and a method may also set the chunk size and radius itself.}
\label{tab:frame-selection}
\end{table}

Attaching an explicit regularizer (Eq.~\eqref{eq:objective_reg}) widens a method's scope automatically, so a framewise method becomes windowed the moment a temporal-smoothness term is attached. The two halves of $\Gamma^{(k)}$ widen from different sources, and the wider governs the map. Its upstream half is framewise for every method, since $\mathcal{A}$ never couples frames, so only an image-space term such as temporal TV widens it. Its downstream half is widened by a neighbor-coupled term on the per-frame parameters, and inherits the prior map's scope whenever it backpropagates through that map.

\subsubsection{\texttt{TSDOptimizer}}
\texttt{TSDOptimizer} owns the parameter part of the solver state in Eq.~\eqref{eq:state_decomp} and the update rule for it. It stores the shared parameter $\boldsymbol{\theta}$ as \texttt{time\_invariant\_params} and the per-frame parameters $\{\boldsymbol{\phi}_t\}$ as \texttt{time\_variant\_params}, kept as separate groups. Its second responsibility is gradient collection. Frames are processed one at a time, each handing the optimizer its contribution to $\boldsymbol{\theta}$ and to its own $\boldsymbol{\phi}_t$. Contributions to $\boldsymbol{\theta}$ accumulate into a single shared buffer, since all active frames contribute to the same quantity, while contributions to $\boldsymbol{\phi}_t$ stay in frame $t$'s own slot. The update is applied once per iteration, after the whole active set has reported. Frames outside the active set report nothing, so their per-frame parameters are left as they were.

Three optimizers are implemented so far, namely plain gradient descent with separate step sizes for the shared and the per-frame group, a wrapper that exposes \texttt{torch.optim} optimizers such as Adam through the same interface, and a per-frame conjugate-gradient solve. Each call to \texttt{step()} performs one data update, and the three differ in its kind. Gradient descent and the Adam wrapper take a gradient step, plain or with momentum, so the outer iterations minimize one fixed objective together. The conjugate-gradient solver takes a proximal step instead, solving a small data-fitting problem around the current estimate, which changes at every iteration, with $M$ inner iterations. Note that, gradient and proximal steps are the also the two standard data updates of PnP methods \cite{kamilov2023plug}.

\subsubsection{\texttt{TSDRegularizer}}

\texttt{TSDRegularizer} implements the optional regularizers of Eq.~\eqref{eq:objective_reg}. A regularizer acts on the generated frame $\mathbf{x}_t$ through $R_{\mathbf{X}}$, on the per-frame parameter $\boldsymbol{\phi}_t$ through $R_{\boldsymbol{\Phi}}$, or on the shared parameter $\boldsymbol{\theta}$ through $R_{\boldsymbol{\theta}}$. Adding one requires passing an object at construction time, with no change to the solver's inner loop. $R_{\mathbf{X}}$ is a sum and can hold a spatial and a temporal penalty together. $R_{\boldsymbol{\Phi}}$ and $R_{\boldsymbol{\theta}}$ each take a single object. Each penalty is a weight $\lambda$ times an unnormalized sum over the elements it acts on, so the weights of different terms are not comparable. The $\ell_2$ penalties sum squares. The total-variation and difference penalties sum $\sqrt{d^2 + \delta^2}$ over each difference $d$, a smoothed absolute value that keeps them differentiable, since every term enters the solver through its gradient.

Each term enters where its quantity is updated. $R_{\mathbf{X}}$ is added to the image-space gradient of Eq.~\eqref{eq:grad_dynamic} before that gradient propagates further. $R_{\boldsymbol{\Phi}}$ is added to the per-frame gradient before it reaches the optimizer. $R_{\boldsymbol{\theta}}$ is added after all frames in the active set have contributed. Some terms couple neighboring frames, such as a smoothness penalty on the reconstructed volume or on a motion trajectory. Such a term declares this coupling, and \texttt{TSDAlgorithm} extends its scope accordingly. Table~\ref{tab:tsd-regularizer} lists the currently implemented regularizers.

\begin{table}[t]
\centering
\footnotesize
\begin{tabularx}{\textwidth}{@{}lll>{\raggedright\arraybackslash}X@{}}
\toprule
Term & Subclass & \texttt{temporal\_scope} & Implemented as \\
\midrule
$R_{\mathbf{X}}$ & \texttt{SpatialRegularizer} & framewise & \texttt{SmoothSpatialTV} \\
$R_{\mathbf{X}}$ & \texttt{TemporalRegularizer} & windowed & \texttt{SmoothTemporalTV} \\
$R_{\boldsymbol{\Phi}}$ & \texttt{VariantParamRegularizer} & framewise & \texttt{VariantL2} \\
$R_{\boldsymbol{\Phi}}$ & \texttt{VariantParamRegularizer} & windowed & \texttt{VariantSmoothDiff} (\texttt{order}=1 or 2) \\
$R_{\boldsymbol{\theta}}$ & \texttt{InvariantParamRegularizer} & n/a & \texttt{InvariantL2} \\
\bottomrule
\end{tabularx}
\caption{The explicit regularizers of Eq.~\eqref{eq:objective_reg}, each implemented as a subclass of \texttt{TSDRegularizer}.}
\label{tab:tsd-regularizer}
\end{table}

\subsubsection{\texttt{MultiGPUEngine}}
\label{subsec:tsd_multigpu}
When \texttt{tomosipo\_dynamic}'s operator is built on several devices, \texttt{TSDAlgorithm} distributes the per-frame reconstruction work over the same devices. Any method built on the backbone therefore runs on multiple GPUs without extra code. This distribution happens above the operator's own device split, and each process still computes its frames with a single-device \texttt{DynamicOperator}.

The temporal scope of a map decides how its frames are assigned to devices. Framewise maps are spread round robin. Windowed maps receive one contiguous run of frames per device, made of whole clips when the prior map is windowed, and exchange their \texttt{temporal\_radius} neighbors at the edges. A global map keeps all frames on one device. \texttt{TSDAlgorithm} makes this assignment once at startup and records it on the operator, which every later step reads. The engine then runs one process per device, spawned at the first step that needs more than one device, and each process keeps a fixed set of frames.

At spawn time, the main process places the shared parameter, the per-frame parameters, the hidden states and the measurements in shared memory. Each worker copies them out once. After that, only gradients travel. Every process applies the same summed gradient to its own copy of the shared parameter, so the copies stay in sync. The sum is formed at every step by an all-reduce of NVIDIA's collective communications library (NCCL) \cite{nccl} through \texttt{PyTorch} \cite{li2020pytorch}, which uses every link at once instead of routing all traffic through the main device. A method without a shared parameter, such as DDS, needs no all-reduce, but its frames are spread across the devices in the same way.

\subsection{Requirements and availability}
Both packages are pure Python and rest on a small set of dependencies, namely \texttt{ASTRA-Toolbox} \cite{van2016fast} for the projection primitives, \texttt{tomosipo} \cite{hendriksen2021tomosipo} for the static geometry and operator abstractions they extend, and \texttt{PyTorch} \cite{li2020pytorch} together with \texttt{NumPy} for array handling and automatic differentiation. The results reported below were produced with \texttt{ASTRA-Toolbox} 2.5.0, \texttt{tomosipo} 0.7.0, \texttt{PyTorch} 2.2.0 under CUDA 11.8, \texttt{NumPy} 1.26.4, and Python 3.12. The \texttt{ASTRA-Toolbox} version matters for the multi-GPU measurements in particular, since earlier releases scale differently on the same hardware. Multi-GPU reconstruction additionally requires NCCL and therefore NVIDIA hardware, whereas everything else runs on a single GPU or on the host. Both packages are available at \url{https://github.com/ezdetum/tomosipo_dynamic} and \url{https://github.com/ezdetum/tsd_algorithms}, together with the configuration files and scripts that reproduce the case studies below.

\section{Case Studies}
\label{sec:casestudies}
All measurements in this section were collected on a server with four NVIDIA GeForce GTX 1080 Ti GPUs (11~GB each), two 8-core Intel Xeon CPUs, and 192~GB of RAM, with the software versions listed above.

\subsection{Forward and Backprojection with \texttt{tomosipo\_dynamic}}
\label{subsec:fwbp}
\begin{figure}[tbp]
    \centering
    \includegraphics[width=0.7\textwidth]{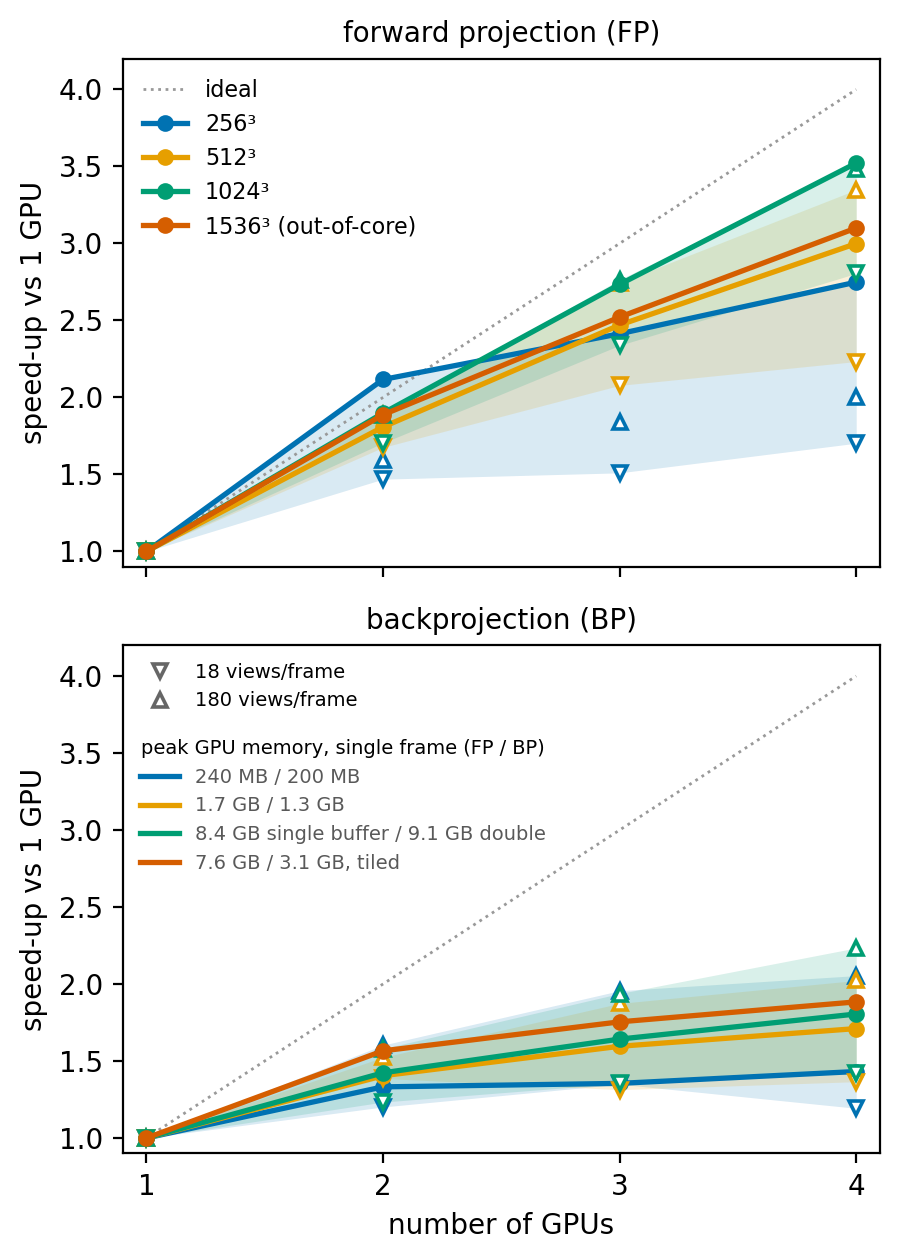}
\caption{Speedup from distributing the frames of a sequence across up to four GPUs, over the same pipeline on one GPU, for the forward projection (top) and the backprojection (bottom), with one line per frame size over sequences of 64 frames. Lines are taken at 90 views per frame, and the shaded band spans 18 to 180 views per frame, with markers at 18 ($\triangledown$) and 180 ($\triangle$). The out-of-core $1536^3$ frames were run at 90 views only. The grey legend gives the measured peak device memory of one frame at 90 views on one GPU, for the forward and the backprojection, and names the path the operator logged wherever it is not double buffering. The distributed result is bitwise identical to the single-GPU result at every point.}
\label{fig:dynop-multigpu}
\end{figure}

We forward projected and backprojected sequences of 16 to 64 frames on one to four GPUs, with frames of $256^3$ to $1536^3$ voxels chosen so that every memory regime of Sec.~\ref{subsec:dynop} occurs. Frames up to $512^3$ were double buffered in order to overlap transfers and projections, the $1024^3$ forward projection fitted on a device only once, and the $1536^3$ frames ($13.5$~GiB each) were tiled by the \texttt{ASTRA-Toolbox} backend. The multi-GPU result was identical to the single-GPU result in every case. It also matched the hand-written loop of Listing~\ref{lst:ts_loop} wherever that loop fits, and for the tiled frames an independent reference computed one slab of the volume at a time. At $1536^3$ the hand-written loop runs out of device memory.

On each device, double buffering overlaps the transfers of one frame with the projection of the next. Compared with a single buffer in the same pipeline, this makes the projection $1.2$ to $1.4$ times faster on one GPU, at the cost of a second set of device buffers, but adds little on four GPUs, $1.09\times$ in the median. Distributing the frames across four GPUs speeds up the forward projection by $2.8$ to $3.5\times$ and the backprojection by $1.4$ to $1.9\times$ (Fig.~\ref{fig:dynop-multigpu}). The backprojection, which returns a full volume to the host for every frame, scales less at every size. Longer sequences raise the speedup of the forward projection, while more views per frame raise the speedup of the backprojection. Only for the smallest frames, which take milliseconds to project, does the speedup vary irregularly with the number of views.

Memory stays bounded by a frame however long the sequence is. The peak device memory and the time per frame are flat in the number of frames, and a tiled $13.5$~GiB frame is projected within $7.6$~GiB of device memory. Since a frame that exceeds a device is tiled on it while whole frames are distributed across devices, out-of-core frames and multi-GPU distribution combine through the same call.

\subsection{SAMCIRT with \texttt{tsd\_algorithms}}

\subsubsection{Implementation}
Simultaneous affine motion-compensated image reconstruction Technique (SAMCIRT) \cite{nguyen2024samcirt} is the most transparent instance of the framework. It carries one shared unknown, the reference volume $\mathbf{x}_0$, one per-frame unknown, the motion parameter $\mathbf{p}_t$, and updates both by plain gradient descent, so every quantity in Eqs.~\eqref{eq:grads_framewise_mirt} and \eqref{eq:update_mirt} has exactly one slot in the backbone. Nothing in the backbone restricts $\mathbf{p}_t$ beyond the requirement that $M_t(\mathbf{p}_t)$ be differentiable in it. Which parameters are available is decided by the warping backend, which the user supplies. The code segment in Table~\ref{tab:mirt_naive} illustrates this with \texttt{ImWIP}~\cite{renders2023imwip}, an external library of image warping operators. It supports affine warps and general deformations given by a dense displacement vector field. For either, it returns the exact adjoint and the analytic derivative, toward translation, rotation, or scaling for an affine warp and toward the displacement field for a deformation. In Table~\ref{tab:mirt_naive} the warping operator supplies the warp and its adjoint, and one \texttt{imwip.diff} call supplies the parameter derivative. For the results reported below we instead implement the translation warp directly, as translation and its adjoint are simple enough to not need an external dependency. Any other differentiable warping implementation enters the same way.

\begin{table}[t]
\centering
\footnotesize
\lstset{style=python, basicstyle=\ttfamily\footnotesize}
\begin{tabular}{@{}ll@{}}
\toprule
Code segment & Framework slot \\
\midrule
\lstinline{for k in range(n_iter):} & \texttt{TSDAlgorithm.run} \\
\lstinline{    grad_x0 = zeros_like(x0)} & \texttt{TSDOptimizer.time\_invariant\_params} \\
\lstinline[style=python]{    for t in range(T):} & \texttt{TSDAlgorithm.step} w/ active set \\
\lstinline[style=python]{        M_t  = M_fn(p)[t]} & \\
\lstinline[style=python]{        x_t  = M_t @ x0} & \texttt{TSDAlgorithm.prior\_map} (override) \\
\lstinline[style=python]{        pred = A[t](x_t)} & \texttt{TSDAlgorithm.upstream\_grads} (backbone) \\
\lstinline[style=python]{        g    = A[t].T(pred - y[t])} & \texttt{TSDAlgorithm.upstream\_grads} (backbone) \\
\lstinline[style=python]{        grad_x0 += M_t.T @ g} & \texttt{TSDAlgorithm.downstream\_grads} (override) \\
\lstinline{         dMx  = imwip.diff(M_t, x0,} & \texttt{TSDAlgorithm.downstream\_grads} (override) \\
\lstinline{                          to=["trans"])[0]} & \\
\lstinline[style=python]{        p[t] -= lr_p * (dMx.T @ g)} & \texttt{TSDOptimizer.time\_variant\_params} \\
\lstinline[style=python]{    x0 -= lr_x * grad_x0} & \texttt{TSDOptimizer.time\_invariant\_params} \\
\bottomrule
\end{tabular}
\caption{SAMCIRT written out by hand, using the external differentiable warp \texttt{ImWIP}~\cite{renders2023imwip}. The right column names the framework slot each line maps into.}
\label{tab:mirt_naive}
\end{table}

\begin{table}[t]
\centering
\footnotesize
\begin{tabularx}{\textwidth}{@{}l
    >{\raggedright\arraybackslash}X
    >{\raggedright\arraybackslash}X@{}}
\toprule
 & \multicolumn{2}{c}{Cost of the change} \\
\cmidrule(l){2-3}
Change & Hand-rolled & Our framework \\
\midrule
Sequence exceeds host memory & read frames from disk inside the loop & pass a \texttt{DynamicData} (single GPU) \\
Several GPUs available & partition frames, reduce $\nabla_{\mathbf{x}_0}$ & set the \texttt{devices} argument \\
Random frame subsets & resample and rescale the gradient & set \texttt{active\_set\_size}, \texttt{frame\_sampling} \\
Temporal resolution & rebuild projectors, regroup $\mathbf{Y}$, resize per-frame state & call \texttt{rebin}, also mid-run \\
Explicit regularization & restructure the loop into overlapping chunks & attach a \texttt{TSDRegularizer} term \\
Checkpoint and resume & save the two tensors & call \texttt{save\_state}/\texttt{load\_state} \\
Compare algorithms & write separate code, no shared benchmark harness & subclass \texttt{TSDAlgorithm} \\
\bottomrule
\end{tabularx}
\caption{Cost of a change to the reconstruction problem of Table~\ref{tab:mirt_naive}, hand-rolled against the same change under the framework.}
\label{tab:mirt-delta}
\end{table}

Table~\ref{tab:mirt_naive} provides a literal transcription of the equations in Sec. \ref{sec:samcirt} against a list of per-frame projectors. It is short, and on a single device with a resident sequence, it is sufficient. However, a realistic acquisition rarely stays there. Once the measurements $\mathbf{Y}$ of a long scan no longer fit in host memory, the loop has to read them from disk frame by frame. Adding a second GPU forces a manual partition of the frames and a reduction across processes to accumulate \texttt{grad\_x0}. Extending the objective with a temporal-smoothness penalty requires coupling neighboring frames with overlapping chunks. None of this appears in Eq.~\eqref{eq:update_mirt}, yet Table~\ref{tab:mirt-delta} shows it is what a deployed reconstruction may eventually call for. \texttt{tomosipo\_dynamic} and \texttt{tsd\_algorithms} absorb these extensions concerning memory residency, multiple GPUs, and coupled regularization. Memory residency, device count, and temporal binning are settled through \texttt{DynamicData}, the \texttt{devices} argument, and \texttt{rebin}, from \texttt{tomosipo\_dynamic}. The active set, an attached regularizer, and the choice of optimizer are settled once inside \texttt{tsd\_algorithms}. What is left for SAMCIRT is describing the acquisition once, declaring which part of the state in Eq.~\eqref{eq:state_decomp} is shared and which is per-frame, and overriding the generative map $\mathbf{x}_t = M_t(\mathbf{p}_t)\mathbf{x}_0$ and its transpose, which are the two overrides \texttt{prior\_map} and \texttt{downstream\_grads} named in Table~\ref{tab:mirt_naive}.

This reduction is not particular to SAMCIRT. Every method of Sec.~\ref{subsec:algoframework} fills the same three maps over the same state decomposition of Eq.~\eqref{eq:state_decomp}, so the multi-GPU engine, the active-set batching, and the regularizers collapse the same way for TD-DIP and for the diffusion samplers, each overriding only the maps it needs, TD-DIP the same two as SAMCIRT and the diffusion samplers the prior map, the data-consistency map, and the hidden step. \texttt{TSDAlgorithm} is a shared algorithmic backbone in this sense, a new method subclasses it the same way SAMCIRT does, so it inherits the same multi-GPU engine, batching, and regularizers rather than needing its own. Comparing two methods under matched data, regularizers, and hardware is then just swapping which subclass runs, the last row of Table~\ref{tab:mirt-delta}.

\subsubsection{Performance}

We reconstruct a synthetic $512\times512\times512$ sequence from projections on a $972\times768$ flat panel detector, one parallel-beam view per frame ($b = 1$), using the same pure translation motion model described above. We test sequence lengths $T \in \{16, 32, 64\}$, with a full active set, $B = T$, timed over 20 steps after five warm-up steps. Translation and its adjoint are simple enough to apply directly in \texttt{PyTorch}, so we warp the whole reference volume $\mathbf{x}_0$ in one call instead of going through \texttt{ImWIP}. The volume and a same-size sampling grid must therefore both fit on a single device at once, a footprint that would differ with \texttt{ImWIP}.

\begin{figure}[tbp]
    \centering
    \includegraphics[width=.65\textwidth]{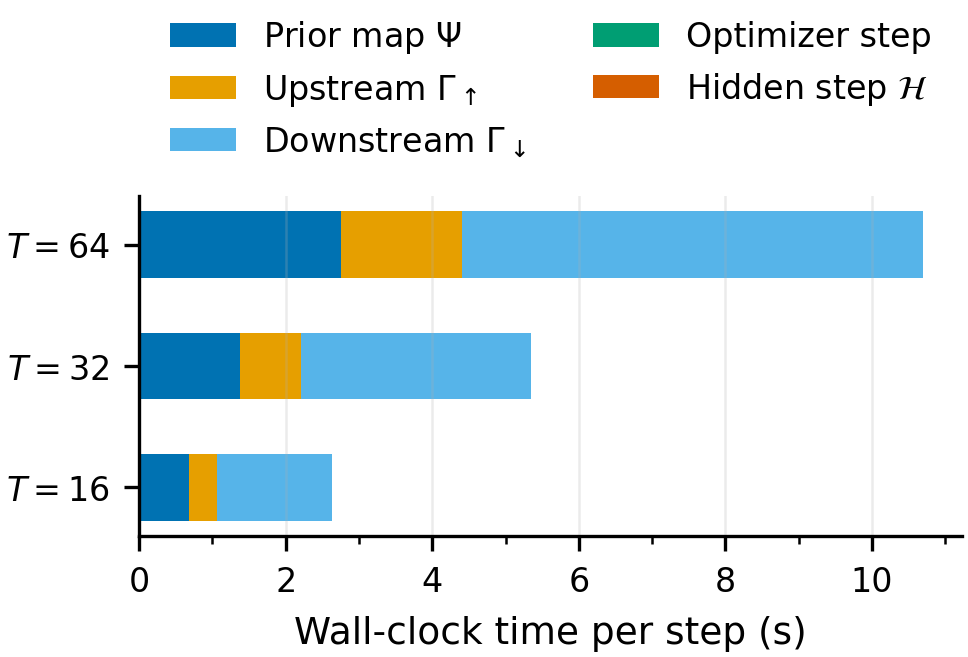}
    \caption{Wall-clock time breakdown per step of a single-GPU SAMCIRT iteration, median over $20$ steps following five warm-up steps, for a $512 \times 512 \times 512$ volume and a detector of size $972 \times 768$, with one parallel-beam view per frame.}
    \label{fig:mirt-breakdown-1gpu}
\end{figure}

Fig.~\ref{fig:mirt-breakdown-1gpu} breaks a single-GPU SAMCIRT step down into its modules. The three maps evaluated per frame take almost the entire step and grow linearly with $T$. The downstream map $\Gamma_{\downarrow}$, the backward pass through the warp that produces $\nabla_{\mathbf{x}_0}$ and $\nabla_{\mathbf{p}_t}$, takes about $60\%$ of the step at every $T$, the prior map $\Psi$ about a quarter and the upstream map $\Gamma_{\uparrow}$ about $15\%$. The optimizer step, a single gradient update of $\mathbf{x}_0$ and the translations, does not depend on $T$ and is negligible, and the hidden step $\mathcal{H}$ is the identity for SAMCIRT. Almost the entire step is therefore work that is distributed frame by frame across GPUs.

\begin{figure}[tbp]
    \centering
    \includegraphics[width=.78\textwidth]{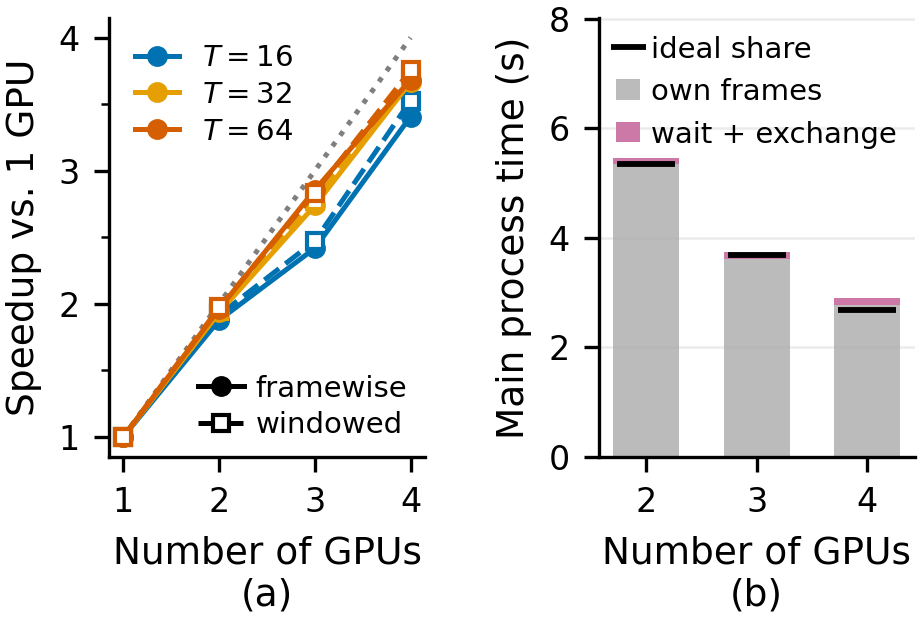}
    \caption{Multi-GPU scaling of SAMCIRT on one to four GPUs. (a) Speedup relative to one GPU, framewise (solid) against the windowed variant (dashed), for sequence lengths $T \in \{16, 32, 64\}$. The dotted line is ideal linear speedup. (b) Time per step of the main process for framewise SAMCIRT at $T = 64$ on two to four GPUs, split into computing its own frames and waiting for the other GPUs plus exchanging the shared gradient. Black marks give the single-GPU time scaled to the main process's share of the frames.}
    \label{fig:mirt-speedup-compare}
\end{figure}

Fig.~\ref{fig:mirt-speedup-compare}(a) reports the multi-GPU speedup for framewise SAMCIRT and for a windowed variant. The windowed variant attaches a temporal total-variation instance of $R_{\mathbf{X}}$, \texttt{SmoothTemporalTV} (Table~\ref{tab:tsd-regularizer}), which couples neighboring frames, so \texttt{TSDAlgorithm} widens $\Gamma$'s temporal scope from framewise to windowed. Framewise SAMCIRT hands each GPU an interleaved share of the frames, whereas the windowed variant gives each GPU a contiguous run and exchanges the motion parameters of the frames at its boundaries. Each GPU regenerates a neighboring $\mathbf{x}_t$ from its own copy of $\mathbf{x}_0$, and the boundary terms join the gradient of $\mathbf{x}_0$ that is summed across GPUs every step anyway, so the coupling adds no second exchange. The two regimes therefore track each other closely at every $T$, reaching $3.69\times$ and $3.75\times$ on four GPUs at $T = 64$. They fall short of the ideal $4\times$ by a roughly fixed cost per step, which weighs more as each GPU's share of the frames shrinks and less as $T$ grows. Fig.~\ref{fig:mirt-speedup-compare}(b) shows this cost for framewise SAMCIRT at $T = 64$. The main process computes its own frames in close to the single-GPU time scaled to its share, and then spends $0.10$ to $0.13$~s per step waiting for the other GPUs and exchanging the gradient of $\mathbf{x}_0$.

On one GPU, the peak memory allocated through \texttt{PyTorch} is $5637$~MiB at $512^3$ and flat across $T \in \{16, 32, 64\}$, since the reference volume and the same-size sampling grid it is warped through dominate, and neither grows with the sequence. The grid involves three coordinates per voxel, which is $1.5$~GiB of that peak. With several GPUs, every process holds its own copy of both, so the memory needed per GPU does not shrink as GPUs are added. Wall-clock time instead grows linearly. Doubling $T$ from $16$ to $32$ to $64$ almost exactly doubles the step, $2.67$~s to $5.35$~s to $10.69$~s on one GPU. 

\subsubsection{Validation on Walnut Data}
\label{sec:valid_samcirt}
We validate the SAMCIRT implementation on a simulated dynamic scan of a walnut. The static reference volume $\mathbf{x}_0$ is the FDK reconstruction of the first walnut from the cone-beam CT walnut collection~\cite{der2019cone}, at $501 \times 501 \times 501$ voxels. We synthesize a dynamic sequence of $T = 20$ frames by choosing a ground-truth translation trajectory $\mathbf{p}_t^{\star} = (p^{\star}_{z,t},\, p^{\star}_{y,t},\, p^{\star}_{x,t})$ for $t = 0,\dots,T-1$ and applying it through the motion model of Sec.~\ref{sec:samcirt}, $\mathbf{x}_t = M_t(\mathbf{p}_t^{\star})\,\mathbf{x}_0$. The trajectory combines a drift with an oscillation, where $x$ decreases linearly from $+10$ to $-10$ voxels over the sequence, $y$ stays at zero, and $z$ oscillates sinusoidally with amplitude $2$ voxels and $T/4$ full periods, $p^{\star}_{z,t} = 2\sin\!\left(\frac{\pi T t}{2(T-1)}\right)$. We forward project the moving object with a parallel-beam geometry onto a $972 \times 768$ flat panel detector, using $80$ views spread uniformly over a full rotation and rebinned into $20$ subscans of $b = 4$ consecutive views each, so every frame is observed under only four rotation angles and the per-frame systems are severely ill-posed. We further corrupt the projections with transmission Poisson noise ($I_0 = 3 \times 10^3$ incident photons per detector pixel, with the line integrals scaled to a peak optical depth of $4$), so the noise is signal-dependent and strongest where the object is thickest.

We reconstruct the same noisy data under seven different settings. A baseline freezes the motion parameters at zero, equivalent to reconstructing as if the object never moved. Plain SAMCIRT jointly estimates the reference volume $\mathbf{x}_0$ and per-frame motion parameters $\mathbf{p}_t$ as in Eq.~\eqref{eq:update_mirt}, taking $\mathbf{p}_t$ as a pure translation along each axis. Every setting runs $600$ iterations over the full active set ($B = T$), from $\mathbf{x}_0 = \mathbf{0}$ with $\gamma_x = 3 \times 10^{-5}$ and, where the motion is estimated, $\gamma_p = 5 \times 10^{-5}$. Four regularized variants each add one penalty from \texttt{TSDRegularizer}, as in Eq.~\eqref{eq:objective_reg}. In parameter space, $R_{\boldsymbol{\Phi}}$ penalizes either first differences of the translation trajectory ($\lambda = 500$) or second differences ($\lambda = 2000$). In image space, a smoothed spatial total-variation penalty $R_{\mathbf{X}}$ acts on every generated frame $\mathbf{x}_t$ and reaches $\mathbf{x}_0$ through the warp ($\lambda = 3 \times 10^{-2}$), and a temporal total-variation instance of $R_{\mathbf{X}}$ couples neighboring frames ($\lambda = 10^{-1}$). These settings are meant to show that each regularizer attaches to the solver and acts as its definition predicts, not to find the best reconstruction, so the weights were picked from a few trial values rather than tuned. Finally, an oracle setting freezes the motion parameters at the ground-truth translations, giving a reference for the quality reachable with exactly known motion. For every setting we report PSNR of the recovered reference volume against the ground-truth walnut and RMSE of the estimated translations in voxels.

\begin{figure*}[tbp]
    \centering
    \includegraphics[width=\textwidth]{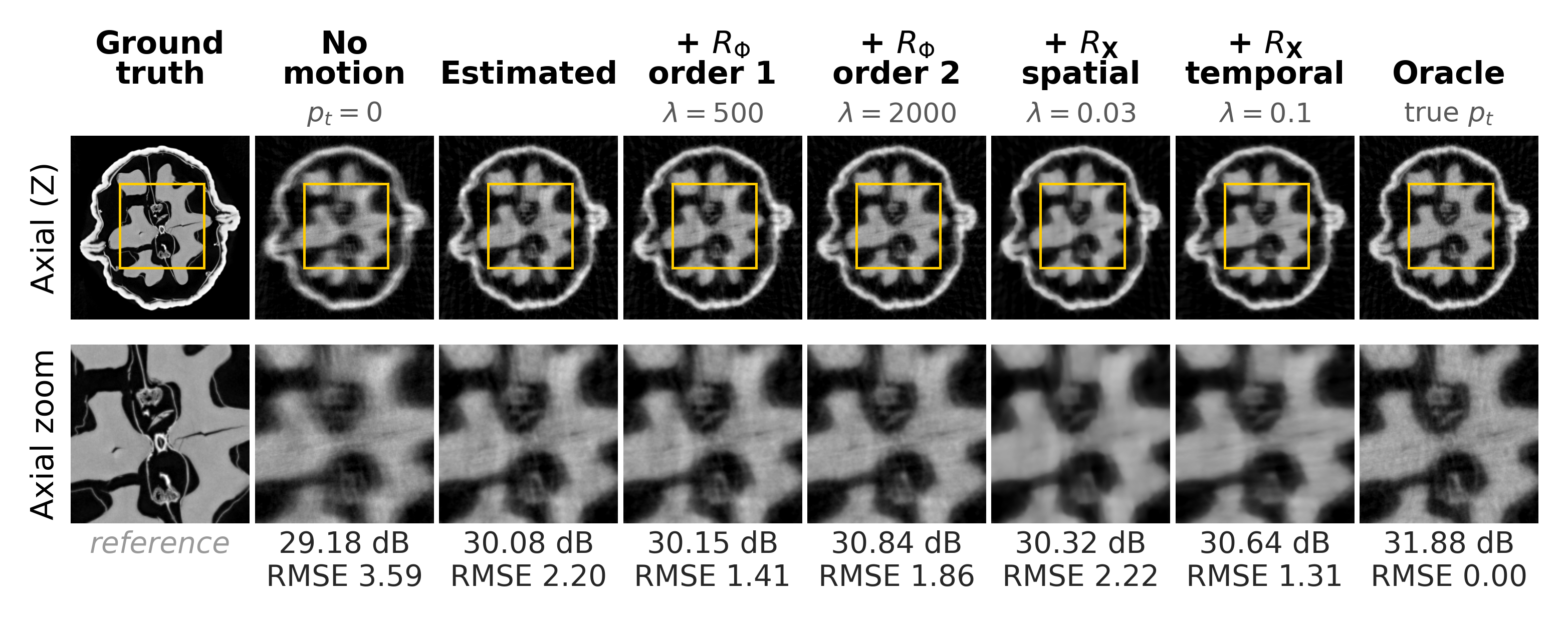}
    \caption{Reconstructed reference volumes for SAMCIRT validation on walnut data. Each column shows the central axial slice of $\mathbf{x}_0$ and an enlargement of the marked region, in a shared gray window, for the ground truth, the uncorrected baseline, joint SAMCIRT without and with the parameter-space penalties $R_{\boldsymbol{\Phi}}$ (order=1 and order=2), the spatial penalty $R_{\mathbf{X}}$, the temporal coupling $R_{\mathbf{X}}$, and the oracle that uses the true motion. Below each column we report the PSNR of the reference volume against the ground truth and the RMSE of the estimated translations in voxels. Coronal and sagittal slices of the same reconstructions are shown in Fig.~S1 of the supplementary material.}
    \label{fig:mirt-walnut-recon}
\end{figure*}

\begin{figure}[tbp]
    \centering
    \includegraphics[width=0.8\textwidth]{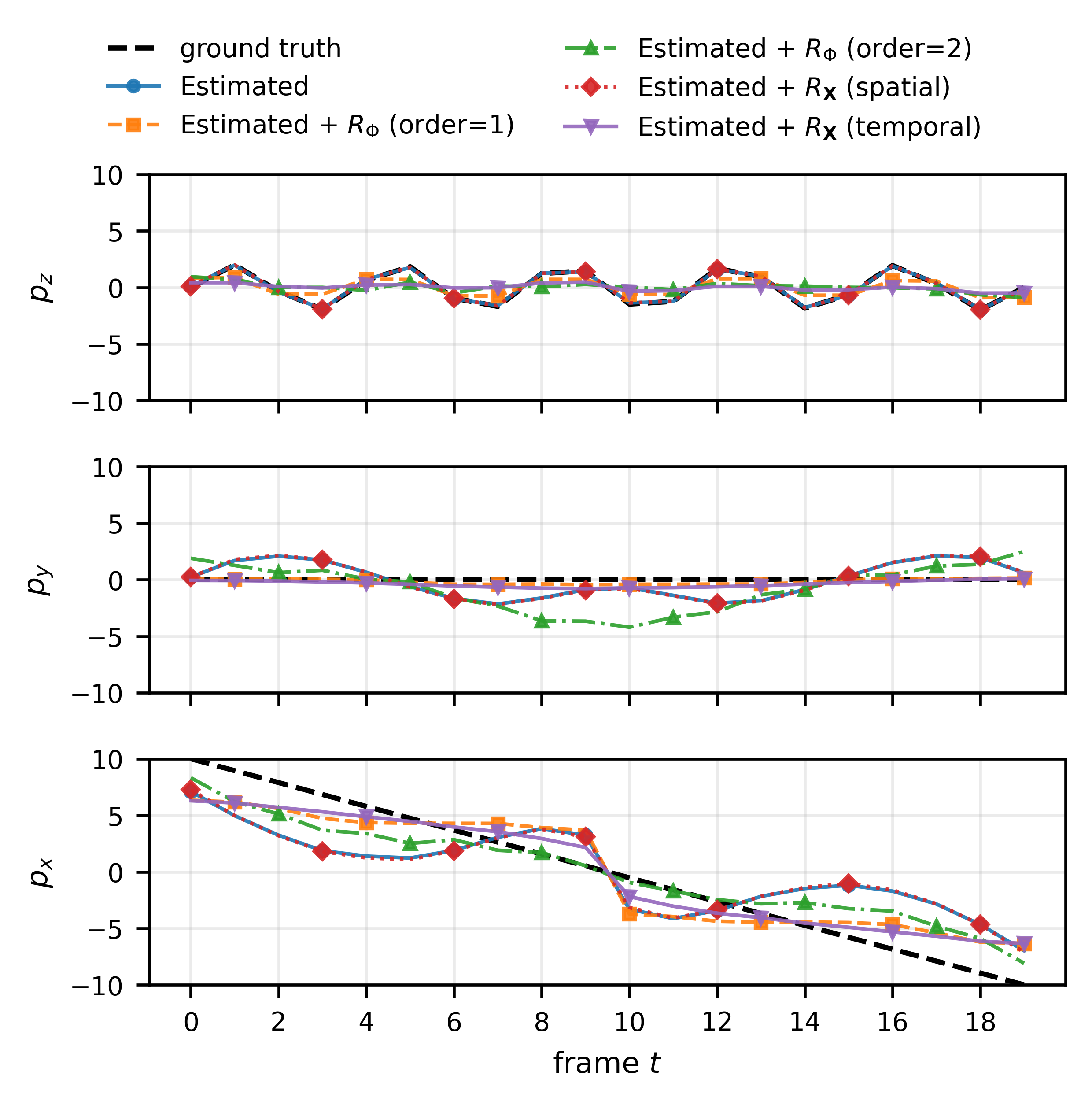}
    \caption{Estimated translation parameters for SAMCIRT validation on walnut data. Each panel shows one translation component over the $T = 20$ frames, with the simulated ground truth dashed in black. Markers are staggered across frames so that coinciding trajectories remain distinguishable, and the uncorrected baseline and the oracle are omitted since their parameters are fixed. The unregularized estimate and the spatially regularized one coincide and track the oscillation along $z$ closely, while the parameter-space penalties and the temporal coupling smooth this oscillation away in favor of a lower overall trajectory error.}
    \label{fig:mirt-walnut-motion}
\end{figure}

Fig.~\ref{fig:mirt-walnut-recon} and Fig.~\ref{fig:mirt-walnut-motion} compare the reconstructed reference volumes and the estimated parameters, respectively. Ignoring the motion blurs the shell and doubles interior edges along the drift direction, giving $29.18$~dB. Joint estimation recovers the oscillation along $z$ almost exactly but compresses the drift along $x$, by up to $5$ voxels mid-way through each half of the sequence, and wanders by up to $2$ voxels along $y$, where the object does not move (motion RMSE $2.20$ voxels). It still sharpens the reconstruction to $30.08$~dB. The priors on the motion parameters reduce the trajectory error to $1.41$ voxels for first differences and $1.86$ voxels for second differences, although both flatten the small oscillation along $z$ that the unregularized estimate was tracking closely. Their trajectories differ as their definitions predict. First differences penalize every change between frames, so the first-difference estimate settles into nearly constant stretches along $x$. Second differences penalize only changes in the rate of drift and leave a linear drift unpenalized, so the second-difference estimate follows the drift along $x$ more closely and reaches $30.84$~dB. The temporal coupling smooths the oscillation away as well, giving the lowest trajectory error among the settings that estimate motion ($1.31$ voxels) and $30.64$~dB. The spatial penalty improves the reconstruction to $30.32$~dB while leaving the motion estimate nearly unchanged ($2.22$ voxels). The oracle reaches $31.88$~dB.

\subsection{TD-DIP with \texttt{tsd\_algorithms}} 
\subsubsection{Implementation}
TD-DIP (cf. Section~\ref{sec:tddip}) swaps SAMCIRT's motion model for a generator network. The shared parameter $\boldsymbol{\theta}$ is the generator's own weights $W$ and the per-frame parameter $\boldsymbol{\phi}_t$ corresponds to the latent codes $\mathbf{z}_t$. As stated in Sec.~\ref{sec:tddip}, \cite{yoo2021time} traces $\mathbf{z}_t$ along a straight line between two random endpoints, so unlike SAMCIRT's motion parameter it is fixed rather than learned, and no gradient toward $\mathbf{z}_t$ is ever computed, only toward $W$. Moreover, TD-DIP carries no hidden state, so the hidden step $\mathcal{H}$ is again the identity, as in SAMCIRT.
\begin{figure}[tbp]
\centering
\begin{minipage}{0.8\textwidth}
\begin{lstlisting}[style=python,
                   basicstyle=\ttfamily\footnotesize,
                   caption={TD-DIP's two overrides against \texttt{TSDAlgorithm}},
                   label={lst:tddip_overrides}]
def prior_map(self, t):
    x_t = self.generator_net(self.z[t])    
    return x_t

def downstream_grads(self, x_t, grad_x_t, t):
    x_t.backward(grad_x_t)
\end{lstlisting}
\end{minipage}
\end{figure}

As seen in Listing~\ref{lst:tddip_overrides}, the two overrides of \texttt{TSDAlgorithm} that SAMCIRT needed become even simpler here, making an efficient implementation of TD-DIP with our framework almost trivial. The prior map is an ordinary \texttt{torch.nn.Module} call differentiable end to end. The downstream map is a single line, \texttt{x\_t.backward(grad\_x\_t)}, letting autograd supply what SAMCIRT's motion operator had to provide explicitly. Neither override changes when \texttt{self.z} turns from fixed into learnable, only the constructor does (see Listing~\ref{lst:tddip_learnable_z}). Each $\mathbf{z}_t$ now becomes \texttt{torch.nn.Parameter}, and we hand the list to the slot SAMCIRT uses for its motion parameters, so the same \texttt{AdamOptimizer} now updates the networks and the latents together. Sitting in the \texttt{time\_variant} parameters slot, the latents inherit multi-GPU reduction, device placement, and checkpointing for free, and a latent outside the active set on a given step simply gets no gradient that step.

\begin{figure*}[t!]
\centering
\begin{minipage}{0.95\textwidth}
\begin{lstlisting}[style=python,
                   basicstyle=\ttfamily\footnotesize,
                   caption={Making TD-DIP's latent trajectory learnable, constructor only},
                   label={lst:tddip_learnable_z}]
net_params = list(self.generator_net.parameters()) 

# fixed: the latents are constants sampled along a precomputed line
self.z = torch.stack([z_start + step * t for t in range(T)])
optimizer = AdamOptimizer(time_invariant_params=net_params,
                          adam=torch.optim.Adam(net_params, lr=lr))

# learnable: each latent is a trainable tensor
self.z = [torch.nn.Parameter(z_start + step * t) for t in range(T)]
optimizer = AdamOptimizer(time_invariant_params=net_params,
                          adam=torch.optim.Adam(net_params + self.z, lr=lr),
                          time_variant_params=[[z_t] for z_t in self.z]) # phi_t
\end{lstlisting}
\end{minipage}
\end{figure*}

A naive version is also easy to write, by passing the whole per-frame loss to autograd through \texttt{tomosipo}'s projector wrapper \texttt{to\_autograd}. Summing that loss over the active set and calling \texttt{backward()} once, however, keeps every frame's graph in memory until the call, and a misplaced \texttt{zero\_grad()} silently corrupts the accumulated gradient. In \texttt{tsd\_algorithms}, \texttt{upstream\_grads} computes $\mathbf{g}_t$ without autograd and \texttt{downstream\_grads} injects it with one \texttt{backward()} call per frame, so memory stays bounded by one frame's graph. \texttt{zero\_grad()} and \texttt{step()} are called once in \texttt{TSDAlgorithm.step}, outside either override, so neither can be misplaced.

\subsubsection{Performance}
We reconstruct a $256\times256\times256$ sequence from simulated projections of a random volume on a $972\times768$ detector. The generator is a 3D version of the original TD-DIP network \cite{yoo2021time}. A fully connected mapping network turns $\mathbf{z}_t$ into an $8^3$ volume, which a convolutional decoder without batch normalization upsamples trilinearly in five stages, with four channels per layer. We sweep the frame count and bin size independently, $T \in \{16, 64\}$ against $b \in \{1, 8, 64\}$. A step here is one gradient update over the full sequence, so the number of active frames equals $T$. We time each combination over $20$ steps after five warm-up steps, and report the median across individually timed steps.

\begin{figure}[tbp]
    \centering
    \includegraphics[width=.65\textwidth]{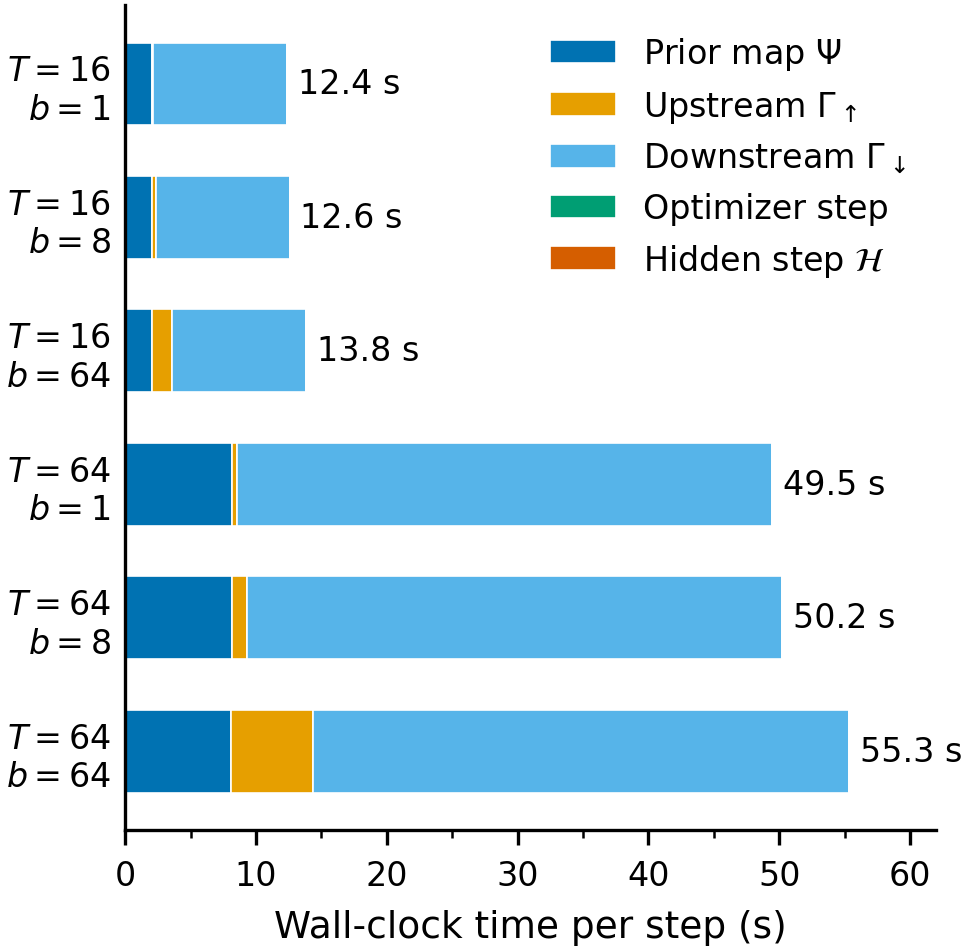}
    \caption{Wall-clock time breakdown per step of a single-GPU TD-DIP iteration by framework map, over the $T \in \{16, 64\}$, $b \in \{1, 8, 64\}$ grid, median over $20$ steps following five warm-up steps, for a $256 \times 256 \times 256$ volume and a detector of size $972 \times 768$. The per-step total is printed at the end of each bar.}
    \label{fig:tddip-breakdown-1gpu}
\end{figure}

Fig.~\ref{fig:tddip-breakdown-1gpu} splits the time of one single-GPU step among the framework maps, and this split is the same for both frame counts. The downstream map $\Gamma_{\downarrow}$ backpropagates into the generator weights for $\nabla_W$. It takes around $82\%$ of the step for $b \le 8$ and $72\%$ at $b = 64$, which is a larger share than SAMCIRT's analytic adjoint took. The prior map $\Psi$ costs $14$ to $16\%$, which means generating the image is far cheaper than differentiating back through it. The per-frame cost of both maps does not depend on $b$, so their time scales only with the frame count. On the other hand, the upstream map $\Gamma_{\uparrow}$'s share grows with $b$, reaching a few percent through $b = 8$ and about a tenth at $b = 64$. The optimizer step is one Adam update of the $3 \times 10^5$ generator weights and takes about $1$~ms, too little to show in the figure. The hidden step is again the identity and costs nothing.

\begin{figure}[tbp]
    \centering
    \includegraphics[width=.78\textwidth]{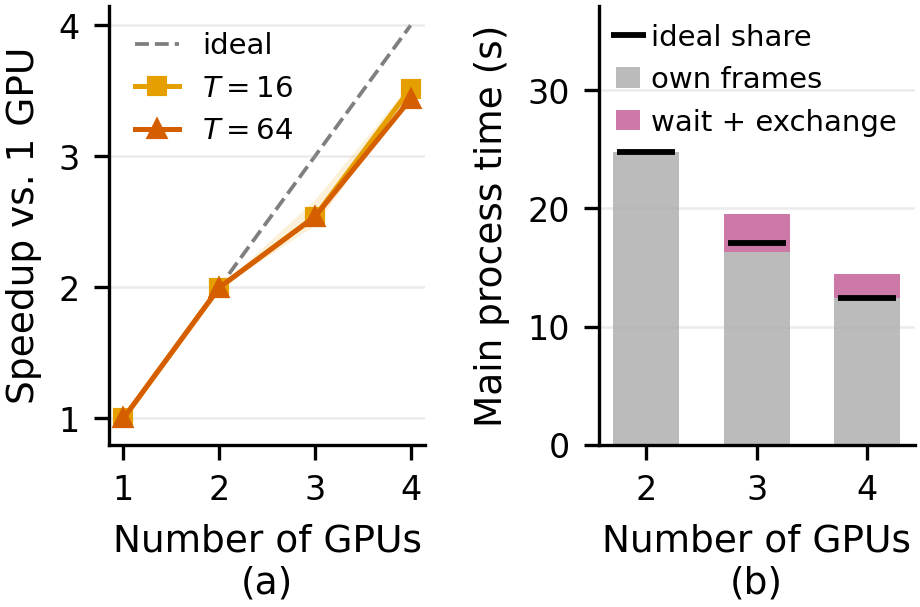}
    \caption{Multi-GPU scaling of TD-DIP on one to four GPUs. (a) Speedup relative to one GPU for $T \in \{16, 64\}$ at $b = 1$. The other bin sizes lie within $0.05\times$ of these lines. Shaded bands span the inter-quartile range over $20$ steps, and the dashed line is ideal linear speedup. (b) Time per step of the main process for $T = 64$ and $b = 1$ on two to four GPUs, split into computing its own frames and waiting for the other GPUs plus exchanging the shared gradient. Black marks give the single-GPU time scaled to the main process's share of the frames.}
    \label{fig:tddip-scaling}
\end{figure}

Fig.~\ref{fig:tddip-scaling}(a) shows how the per-step time scales as frames are split across GPUs. Each device runs the generator on its own share, the weight gradients are summed across GPUs, and every GPU applies the same update. Two GPUs halve the step, and three and four reach $2.5\times$ and $3.5\times$, with curves that barely differ across the $T$ and $b$ tested. Panel (b) locates the shortfall. The main process finishes its own frames in almost exactly the time a single GPU would need, so the forward and backward work itself divides perfectly. The gap appears in the update step, which needs gradients from every GPU and so waits for the slowest one. With three or four GPUs, the others finish later than the main process does. With three GPUs, part of this is the uneven split, since $64$ frames do not divide evenly by three. Gradient summation is not the cause, since the tensors are only $1.1$~MiB. The second GPU runs the same worker code without lagging, which points to the hardware rather than the framework, but we did not identify the cause further.

On one GPU, the peak memory allocated through \texttt{PyTorch} is $1638$~MiB at $b = 1$ and $1817$~MiB at $b = 64$, where each frame's sinogram is larger, and flat across $T \in \{16, 64\}$. Since the frames run one after another, only one frame's activations are held at a time, so the peak depends on the model rather than on the sequence length. With several GPUs, every process holds its own copy of the network and one frame's activations, so the memory needed per GPU does not shrink as GPUs are added. Wall-clock time grows linearly with $T$, specifically a step takes $12.4$~s at $T = 16$ and $49.6$~s at $T = 64$ on one GPU at $b = 1$, roughly $14\%$ more at $b = 64$.

\subsubsection{Validation on Experimental LavaLamp Data}
This case study validates TD-DIP by checking that it behaves as expected when run through the framework, using an experimental dataset: The LavaLamp dataset is a long, continuous cone-beam acquisition of a tailor-made, temperature-driven, two-phase fluid-flow system placed on the rotation table of a laboratory X-ray CT scanner in the FleX-ray Lab at CWI in Amsterdam \cite{coban2020explorative}. Video~S1 in the supplementary material shows a recording of the experiment. Using a nominal exposure time of $40$ms, views are recorded with a flat panel detector ($326 \times 486$ pixels using $4 \times 4$ hardware binning) while the table rotates $3.0^\circ$. For this case study, we take a specific time window of $360$ consecutive views (spanning three full rotations) during which the fastest dynamics of the whole experiment happened. We reconstruct on a $256 \times 256 \times 256$ voxel grid. The object never stops moving during the scan, and there is no separate scan of it at rest. We use a specific pre-processing technique to artificially remove the projection data of the glass filled with the transparent liquid from the projections. The reconstructed images therefore only show the wax, i.e., the in-transparent liquid. The full dataset and the pre-processing scripts will be released upon acceptance. 

We run TD-DIP on the same $360$ views five times, each time with a different bin size $b \in \{1, 5, 20, 60, 180\}$, which gives $T \in \{360, 72, 18, 6, 2\}$ frames. All runs use the same network and settings (Table~S1 in the supplementary material) and the same $1000$ iterations, and every iteration uses all frames. Changing $b$ takes a single \texttt{rebin} call. The model, the optimizer, and the multi-GPU engine are the same for all cases. Every case builds its operator across all four GPUs, so \texttt{tddip()} runs its multi-GPU engine, one worker process per GPU with the network weights all-reduced each step.

\begin{figure}[tbp]
    \centering
    \includegraphics[width=.5\columnwidth]{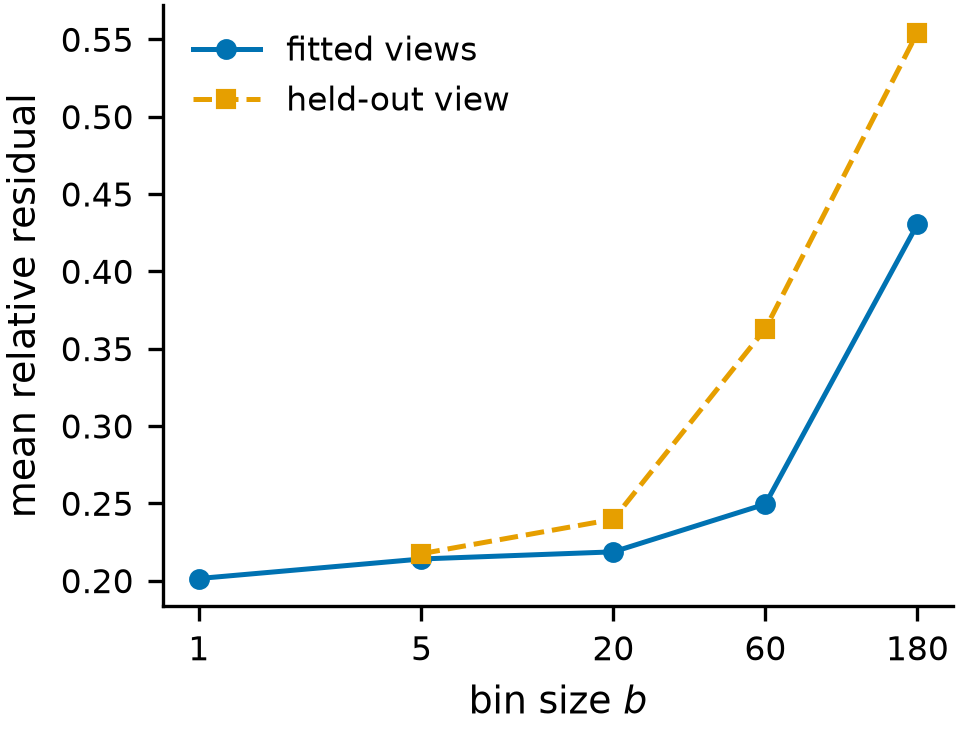}
    \caption{Mean relative reprojection residual against bin size, on the views used for the fit (all five bin sizes) and on the held-out view of each bin (undefined at $b = 1$). The two track closely through $b = 20$ and separate from $b = 60$ on, a signature of intra-bin motion.}
    \label{fig:tddip-lava-consistency}
\end{figure}

With no reference volume, reconstruction quality is judged by assessing data-consistency using cross-validation. Namely, since the average per-frame relative residual on the fitted views, i.e., $\lVert \mathbf{A}_t \mathbf{x}_t - \mathbf{y}_t \rVert / \lVert \mathbf{y}_t \rVert$, can also be driven down by overfitting them, we hold one view per bin out of the fit (refitting at $b - 1$ views per frame) and reproject each fitted frame onto its unseen view. For $b = 1$, we cannot apply this procedure. Fig.~\ref{fig:tddip-lava-consistency} plots both against bin size. The fitted residual stays near $0.2$ through $b = 20$, then climbs to $0.25$ at $b = 60$ and $0.43$ at $b = 180$, where a single static frame can no longer fit views taken over more than a full rotation of the moving wax blobs. The held-out residual tracks the fitted one closely through $b = 20$, then pulls away ($0.36$ against $0.25$ at $b = 60$, and $0.55$ against $0.43$ at $b = 180$). Where the two agree, the frame predicts views it was not fitted to and genuinely explains the data. 

\begin{figure*}[t!]
    \centering
    \includegraphics[width=\textwidth]{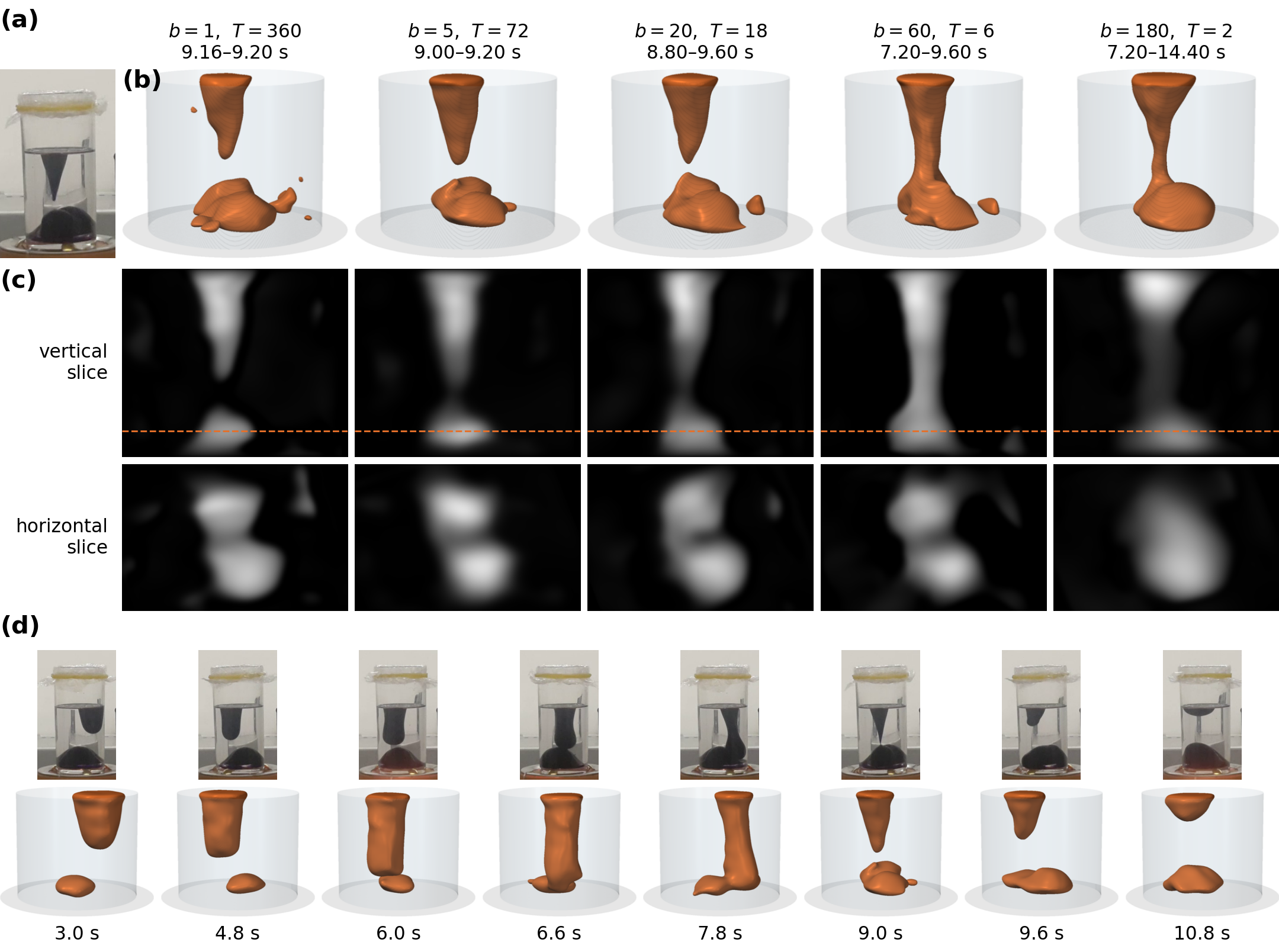}
    \caption{The LavaLamp acquisition and its reconstruction for different bin sizes. (a) The video frame $9.16$~s into the $14.4$~s window (cf. Video~S1). (b) For each bin size $b$, the reconstructed frame that contains $9.16$~s, with the time span it covers above it. (c) Reconstructed values of the same frames on one gray scale, without smoothing or thresholding, in the vertical plane facing the camera through the upper mass and in the horizontal plane at the dashed line, with the camera at the bottom edge. (d) Video frames above the $b = 5$ reconstruction at the same instants, labeled with the start of each $0.2$~s frame. The renderings are surfaces at one density threshold for all $b$, seen from the direction of the video camera.}
    \label{fig:tddip-lava-combined}
\end{figure*}

Fig.~\ref{fig:tddip-lava-combined} shows the reconstruction over the sweep next to the video of the experiment. The sample stage rotates during the scan, so each rendering is drawn from the direction the camera faced at that moment. The detector covers only the part of the glass below the plate. It sees the whole upper wax mass but only the top of the wax resting at the bottom. The lower blob therefore looks smaller than in the video. Fig.~\ref{fig:tddip-lava-combined}(d) follows the $b = 5$ reconstruction through the window. The upper mass descends, touches the lower blob, pinches off and retracts. These events occur in the same order as in the video, and at the same times within the synchronization uncertainty of about $0.3$~s. Fig.~\ref{fig:tddip-lava-combined}(b) and (c) compare bin sizes at $9.16$~s. At this time, the upper mass hangs above the lower blob on a thread-thin neck. With small bins, each frame has only a few views. The upper mass still narrows to a tip above the lower blob, as in the video. The thin neck appears at most as faint material below the rendering threshold. At $b = 1$, each frame has a single view, which barely constrains the reconstruction. The prior takes over instead. This volume has the most small isolated pieces, even though its fitted residual is the lowest. With large bins, each frame contains views from a wider rotation range, and the wax keeps moving during that range. One static frame cannot match all of these views. The $b = 60$ frame spans the $2.4$~s in which the wax column formed and pinched off. It shows a solid column. At $b = 180$, the neck is smeared into a bridge. The lower blob has two lobes that stay separate in the horizontal slice up to $b = 60$. At $b = 180$, they merge into one. Fig.~S2 in the supplementary material follows this horizontal plane through the window for all bin sizes, and Video~S2 shows the reconstructions of all bin sizes next to the video over the whole window.

\subsection{DDS with \texttt{tsd\_algorithms}}  

\subsubsection{Implementation}
DDS (cf. Section \ref{sec:dds}) replaces the hand-crafted generative map with a pretrained denoiser. This was applied to video inverse problems in \cite{kwonsolving}, using an image diffusion model as a per-frame spatial prior. Temporal coupling came from fixed stochasticity, namely the authors proposed reusing the same noise realization across frames at each reverse step to keep adjacent frames coherent. Here, we instead treat the diffusion model as a spatio-temporal prior as in \cite{zhang2025step}, so a single call scores a whole clip of frames jointly. This exemplifies a coupled prior map, as described in Section~\ref{subsec:algoframework}.

In the state decomposition of Eq.~\eqref{eq:state_instantiation}, the shared parameter slot $\boldsymbol{\theta}^{(k)}$ is empty for DDS. The per-frame parameter $\boldsymbol{\phi}_t^{(k)}$ carries the clean estimate $\hat{\mathbf{x}}_t^{(k)}$, and the hidden variable $\mathbf{h}_t^{(k)}$ carries the noisy diffusion state $\mathbf{x}_t^{(\tau_k)}$. The data-consistency map has no second map to backpropagate through, so \texttt{downstream\_grads} does not need to be overridden. It reuses $\mathcal{A}$ and $\mathcal{A}^\top$ and solves for $\hat{\mathbf{x}}_t^{(k)}$ with $M$ conjugate-gradient iterations (Eq.~\eqref{eq:dds}), placing a \texttt{CGOptimizer} in the optimizer slot. The hidden step is no longer the identity map: $\mathcal{H}^{(k)}$ advances each $\mathbf{x}_t^{(\tau_k)}$ to $\mathbf{x}_t^{(\tau_{k+1})}$ by DDIM \cite{song2021denoising}. This slot assignment is specific to DDS. Other diffusion-based solvers can populate these slots differently. For instance, DPS would keep the same $\boldsymbol{\phi}/\mathbf{h}$ split, but instead of solving with CG it would override \texttt{downstream\_grads} to pull the gradient back through the Tweedie Jacobian and take a single gradient step on $\boldsymbol{\phi}_t$ (Eq.~\eqref{eq:correction_dps}). Both $\Gamma^{(k)}$ and $\mathcal{H}^{(k)}$, on the other hand, are framewise, matching what framewise DDS would run. 

\begin{figure*}[t!]
\centering
\begin{minipage}{0.98\textwidth}
\begin{lstlisting}[style=python,
                   basicstyle=\ttfamily\footnotesize,
                   commentstyle=\color{gray}\itshape,
                   caption={DDS's prior map and hidden step against \texttt{TSDAlgorithm}, with the scope declarations that describe the joint prior's temporal reach},
                   label={lst:ddsvideo_overrides}]
class DDSVideoAlgorithm(TSDAlgorithm):
    prior_map_temporal_scope = 'windowed'           # scores a clip, not a frame
    temporal_chunk_size = 32                        # clip length of the prior
    temporal_radius = 0                             # clips do not overlap
    downstream_differentiates_prior_map = False     # makes Gamma framewise

    def prior_map(self, t_list, state):
        h = state.h[t_list]                         # noisy sequence
        x0, eps = self._denoise_video(h, self.tau)  # model call + Tweedie denoiser
        for i, t in enumerate(t_list):
            state.phi[t][0].copy_(x0[i])            # CG refines it in place
        return {t: (x0[i], {"eps": eps[i]})         # (x_t, aux_t) per frame
                for i, t in enumerate(t_list)}

    def hidden_step(self, state, frame_results):
        for t, r in frame_results.items():
            # DDIM step from tau_k to tau_{k+1}
            state.h[t] = ddim_step(state.phi[t], r["eps"],
                                   self.tau, self.tau_next)
\end{lstlisting}
\end{minipage}
\end{figure*}

In Listing~\ref{lst:ddsvideo_overrides}, the prior map runs the pretrained model once on a whole clip of frames, where SAMCIRT and TD-DIP call their generative map one frame at a time. All three override the same method, \texttt{prior\_map}. A framewise map receives a single frame index and a coupled map the list of frames it covers, and a map that needs auxiliary data later in the iteration, such as the predicted noise here, returns it alongside each frame. The override itself does nothing to tie the frames together, since the coupling comes entirely from the pretrained model. The model enters as a serialized TorchScript module with a fixed input and output tensor shape, so \texttt{tsd\_algorithms} never imports its source, and without a checkpoint the prior falls back to $\epsilon_W \equiv 0$, which leaves plain data consistency. What the override does declare is how far the model reaches across frames, through the class attributes at the top of the listing. The prior map is windowed, \texttt{temporal\_chunk\_size} is the clip length the model was trained on and \texttt{temporal\_radius} is zero, declared the same way a temporal regularizer declares its reach (Table~\ref{tab:tsd-regularizer}). A sequence longer than one clip is split into clip-length chunks, which the backbone evaluates in turn within each step or in parallel on several GPUs. Each frame keeps its own position on the diffusion schedule, so the active set may hold any whole number of clips. Here the chunks stay uncoupled, and coupling them, for instance by sharing noise across chunks as in the fixed-stochasticity idea of \cite{kwonsolving}, is left to future work. Finally, setting \texttt{downstream\_differentiates\_prior\_map} to false tells the backbone that the data-consistency map never differentiates through the prior map, so it keeps its framewise scope and the per-frame CG solves stay independent.

One iteration runs the three maps in turn. \texttt{prior\_map} denoises the noisy state $\mathbf{x}_t^{(\tau_k)}$ into a clean estimate through the frozen $\epsilon_W$ and Tweedie's formula (Eq.~\eqref{eq:tweedie}) and writes it into the per-frame slot $\boldsymbol{\phi}_t$. The \texttt{CGOptimizer} then increases the data-consistency of $\boldsymbol{\phi}_t$ via Eq.~\eqref{eq:dds}. \texttt{hidden\_step} takes the refined $\boldsymbol{\phi}_t$ and the stored $\epsilon$ and advances $\mathbf{x}_t^{(\tau_k)}$ to $\mathbf{x}_t^{(\tau_{k+1})}$ by one DDIM step. The optimizer slot is the same one SAMCIRT fills with a \texttt{GDOptimizer} and TD-DIP with an \texttt{AdamOptimizer}. DDS puts a \texttt{CGOptimizer} there, which runs an inner solve rather than a single step, and nothing else in the backbone changes.

\subsubsection{{Performance}}
We reconstruct a 2D sequence of $256 \times 256$ frames, projected onto a $363$-pixel detector at $b = 8$ parallel-beam views per frame. The prior was trained on clips of $32$ frames, so the sequence length sets the number of chunks. We sweep $T \in \{32, 64, 128, 256\}$, giving $1$, $2$, $4$ and $8$ chunks. Each run takes $100$ reverse diffusion steps with five conjugate-gradient iterations per frame ($M = 5$ in the notation of \cite{chungdecomposed}) and DDIM stochasticity $\eta = 0.85$, where $\eta = 0$ gives a deterministic sampler and $\eta = 1$ recovers DDPM. We time $20$ reverse steps after five warm-up steps and report the median. The breakdown by map comes from five further steps that synchronize after every map.

\begin{figure}[tbp]
    \centering
    \includegraphics[width=.65\textwidth]{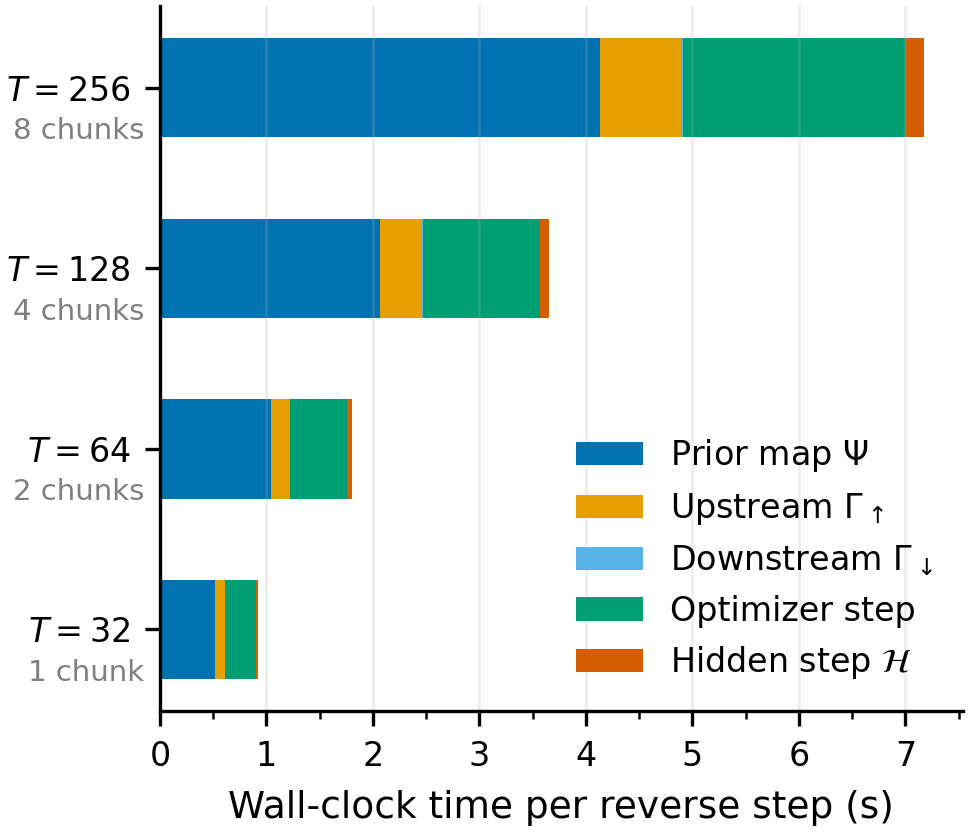}
    \caption{Wall-clock time per reverse step of a single-GPU DDS iteration, broken down by framework map, for $T \in \{32, 64, 128, 256\}$ ($1$, $2$, $4$ and $8$ chunks of $32$ frames). Mean over five instrumented steps run after the timed ones, for $256 \times 256$ frames and a $363$-pixel detector with eight views per frame.}
    \label{fig:dds-breakdown-1gpu}
\end{figure}

Fig.~\ref{fig:dds-breakdown-1gpu} breaks the single-GPU step into the framework maps. The prior map $\Psi$ takes $56$ to $58\%$ of the step, the CG solve in the optimizer $29$ to $31\%$, the upstream gradient about $10\%$ and the hidden step $\mathcal{H}$ about $2\%$. Per frame, $\Psi$ costs about $16$~ms and the CG solve $8.2$ to $9.0$~ms at every sequence length, so the step grows linearly with $T$. The downstream map takes $0.2$ to $0.3\%$. This is the reverse of SAMCIRT and TD-DIP, where backpropagating through the generative map made the downstream map the dominant cost, at about $60\%$ and $82\%$ of the step. DDS never differentiates the prior map, since $\boldsymbol{\phi}_t$ is the image itself. Its data-consistency cost sits in the optimizer's CG solve instead, which reuses $\mathcal{A}$ and $\mathcal{A}^\top$ and never touches the model. SAMCIRT and TD-DIP spend only milliseconds in the same slot.

\begin{figure}[tbp]
    \centering
    \includegraphics[width=.78\textwidth]{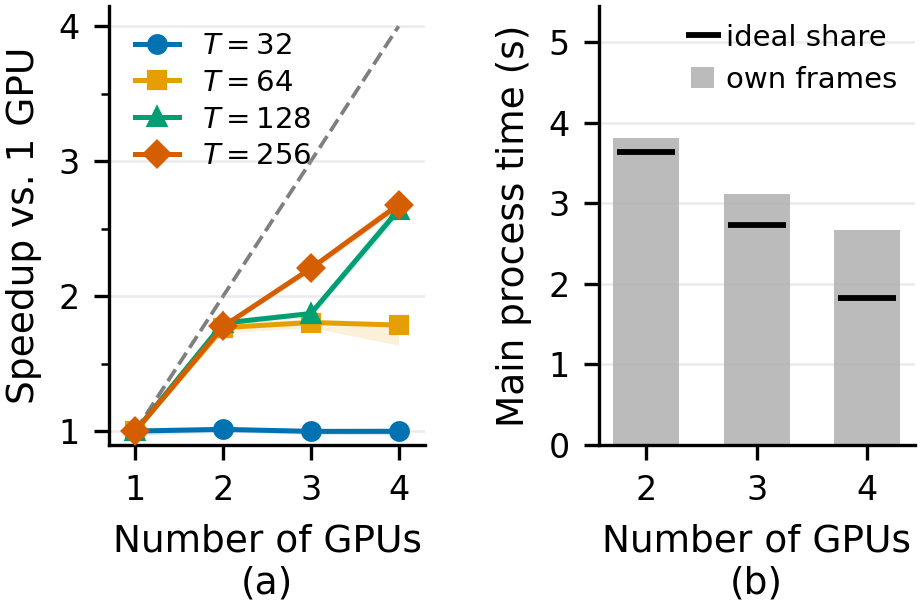}
    \caption{Multi-GPU scaling of DDS on one to four GPUs. (a) Speedup relative to one GPU, one line per sequence length. The unit of parallelism is a chunk of $32$ frames, so $T$ fixes the attainable ceiling. Shaded bands span the inter-quartile range over $20$ steps, and the dashed line is ideal linear speedup. (b) Time per step the main process spends on its own chunks for $T = 256$ on two to four GPUs, the sum of its maps in the instrumented pass. Black marks give the single-GPU time scaled to the main process's share of the frames.}
    \label{fig:dds-scaling}
\end{figure}

Fig.~\ref{fig:dds-scaling} distributes the chunks across GPUs. The unit of parallelism is a whole chunk, because the prior only scores complete video clips. At $T = 32$ there is a single chunk, so the backbone does not spawn workers and the curve stays near $1\times$. At $T = 64$ there are two chunks. Two GPUs reach $1.77\times$, and a third and fourth device add nothing, giving $1.80\times$ and $1.79\times$. The longer sequences use all four devices and reach $2.64\times$ at $T = 128$ and $2.68\times$ at $T = 256$, short of the chunk-limited ceiling of $4\times$. The shortfall comes from the projector. DDS exchanges no gradients between GPUs, and the prior map takes the same time per chunk on one and four GPUs. Fig.~\ref{fig:dds-scaling}(b) shows that the main process does not wait for the other GPUs either. Instead, its own chunks take longer when all four GPUs run, $2.67$~s in the instrumented pass against $1.82$~s for a quarter of the single-GPU step. The extra time is spent in $\mathcal{A}_t$ and $\mathcal{A}_t^\top$, which every frame calls many times per step, in the upstream gradient and in each CG iteration. Each call projects a single slice at eight views, so most of its time is a fixed cost of the call rather than the projection itself, and this cost grows when four processes project at the same time. The larger projections of SAMCIRT reach $3.7\times$ on the same GPUs.
 
Memory is bounded by the prior rather than by the sequence. On one GPU, the peak memory allocated through \texttt{PyTorch} rises from $2382$~MiB at $T = 32$ to $2670$~MiB at $T = 256$. Almost all of it is the activation memory of one forward pass of the prior over a $32$-frame clip, as the network itself holds only $9.6$M parameters (about $37$~MiB), and the rest is sequence state. With several GPUs, every process still runs the prior on whole clips, so the memory needed per GPU does not shrink as GPUs are added. Sequence length therefore costs DDS time, from $0.92$ to $7.27$~s per reverse step on one GPU, and almost no memory.

\subsubsection{Validation on Breathing Shepp-Logan}
\label{sec:valid_dds}
We validate the DDS implementation on a simulated sequence with the frame size and detector of the performance study above. The object is a breathing Shepp-Logan phantom of $T = 32$ frames at $256 \times 256$ pixels, where frame $t$ is the phantom isotropically rescaled by $s_t = 1 - 0.15\sin(2\pi t / T)$ and cropped back to the grid. The sequence completes one breathing cycle, most contracted at $t = 8$ and most expanded at $t = 24$, where the outer boundary leaves the field of view. The scan consists of $T b$ parallel-beam views in total, spaced uniformly over half a rotation and recorded on a $363$-pixel detector, which are split into the $T$ frames by interleaved rebinning. Frame $t$ receives views $t, t + T, t + 2T, \dots$, so its $b$ views are spread evenly over $180^\circ$. As for TD-DIP, this is a single \texttt{rebin} call on the scan geometry. We sweep the number of views per frame over $b \in \{4, 8, 16, 32\}$ on noise-free data.

The prior enters the framework as a pretrained model, a space-time U-Net trained for $10^5$ steps on video clips of $32$ frames. Its training set follows the idea of \cite{thomsen2026towards}. The Shepp-Logan phantom is a superposition of ten ellipses, each defined by its center, axes, orientation and intensity, so randomizing these few parameters generates a training distribution that is matched to the test object. We carry this idea from single images to clips by making the motion parametric as well. Each clip first draws an anatomy that stays fixed over all its frames. Starting from the ellipses of the modified Shepp-Logan phantom, it scales the two axes of every ellipse independently by a factor in $[0.85, 1.15]$ and its intensity by a factor in $[0.8, 1.2]$, and places the phantom under a random rotation within $\pm 15^\circ$, a shift of up to $2.5\%$ of the field of view and a scale in $[0.9, 1.1]$. The clip then breathes by rescaling this anatomy isotropically by $s_t = 1 - a\, w_t$, where $w_t \in [0, 1]$ is a smooth periodic waveform whose inhale is faster than its exhale. The depth $a \in [0.05, 0.2]$, a period between half and twice the clip length, the phase and the inhale share of $30$ to $50\%$ of a cycle are drawn per clip, so the prior learns a family of breathing patterns rather than a single trajectory. Every frame is rendered analytically from the ellipse equations at $256 \times 256$ pixels. We generate $5000$ such clips and train on $4750$ of them. The test sequence, on the other hand, is generated by rescaling the standard phantom along a plain sine wave, so it is not part of the training set. Its breathing also swings further, between $0.85$ and $1.15$, while every training clip only contracts, by at most $20\%$. This places the test sequence partly outside the training distribution, as Fig.~S3 in the supplementary material shows against clips drawn from the training set. Since $T$ equals the clip length, the sequence forms a single chunk. The sampler settings are those of the performance study. Its $M$ conjugate-gradient iterations solve the regularized form of Eq.~\eqref{eq:dds}, the proximal map $\hat{\mathbf{x}}_t^{(k)} \leftarrow \arg\min_{\mathbf{x}} \tfrac{1}{2}\|\mathbf{x} - \hat{\mathbf{x}}_t^{(k)}\|^2 + \tfrac{\gamma}{2}\|\mathcal{A}_t\mathbf{x} - \mathbf{y}_t\|^2$ with $\gamma = 10$, starting from the denoised frame, and the result is clipped to $[0, 1]$.

We compare the trained prior against the implementation's fallback $\epsilon_W \equiv 0$, holding everything else fixed. With this fallback, Tweedie's estimate (Eq.~\eqref{eq:tweedie}) only rescales and clips the noisy state, so the iteration still runs per-frame CG solves and DDIM updates, but no map couples the frames. Any temporal coherence the trained prior adds must therefore come from its single joint call across frames. Since most of the phantom is static, a reconstruction can score well in PSNR while still blurring or missing the motion. To measure the motion directly, we subtract from every frame the temporal mean $\bar{\mathbf{x}}$ of its sequence, i.e., $\mathbf{x}_t - \bar{\mathbf{x}}$, and report the correlation $r$ between this change in the reconstruction and in the ground truth over all frames and pixels, together with the mean PSNR over frames. A value of $r = 1$ means the reconstructed motion matches the true motion in location and timing, and $r = 0$ means the two are unrelated.

\begin{figure*}[t!]
    \centering
    \begin{minipage}[b]{0.63\textwidth}
        \begin{subfigure}[b]{\textwidth}
            \centering
            \includegraphics[width=\textwidth]{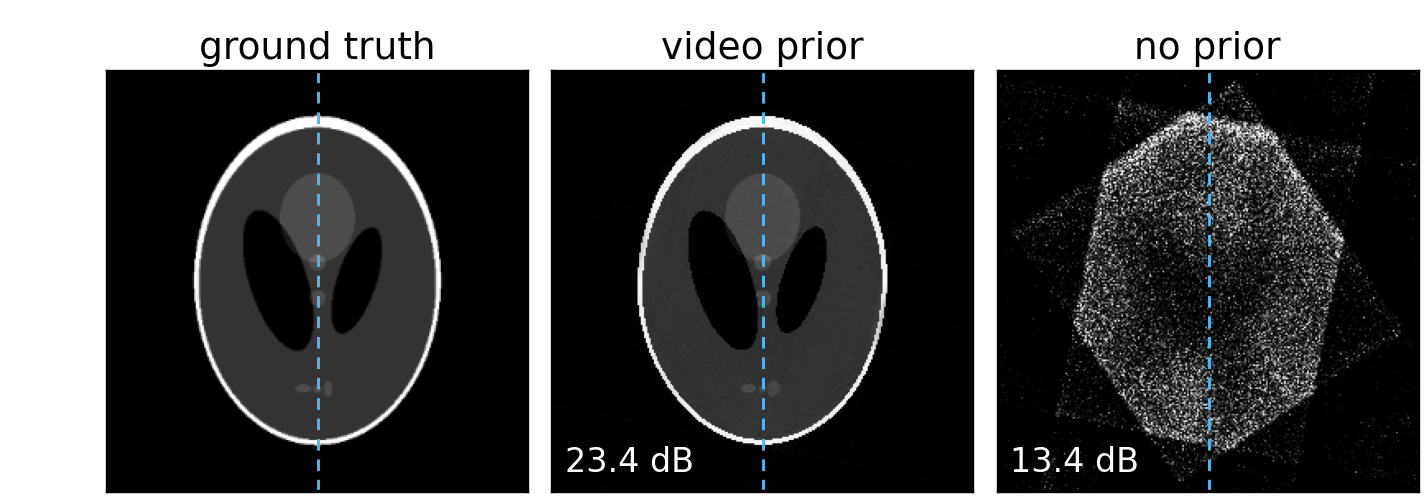}
            \caption{Frame $t = 8$.}
            \label{fig:dds-sl-frames}
        \end{subfigure}
        \\[4pt]
        \begin{subfigure}[b]{\textwidth}
            \centering
            \includegraphics[width=\textwidth]{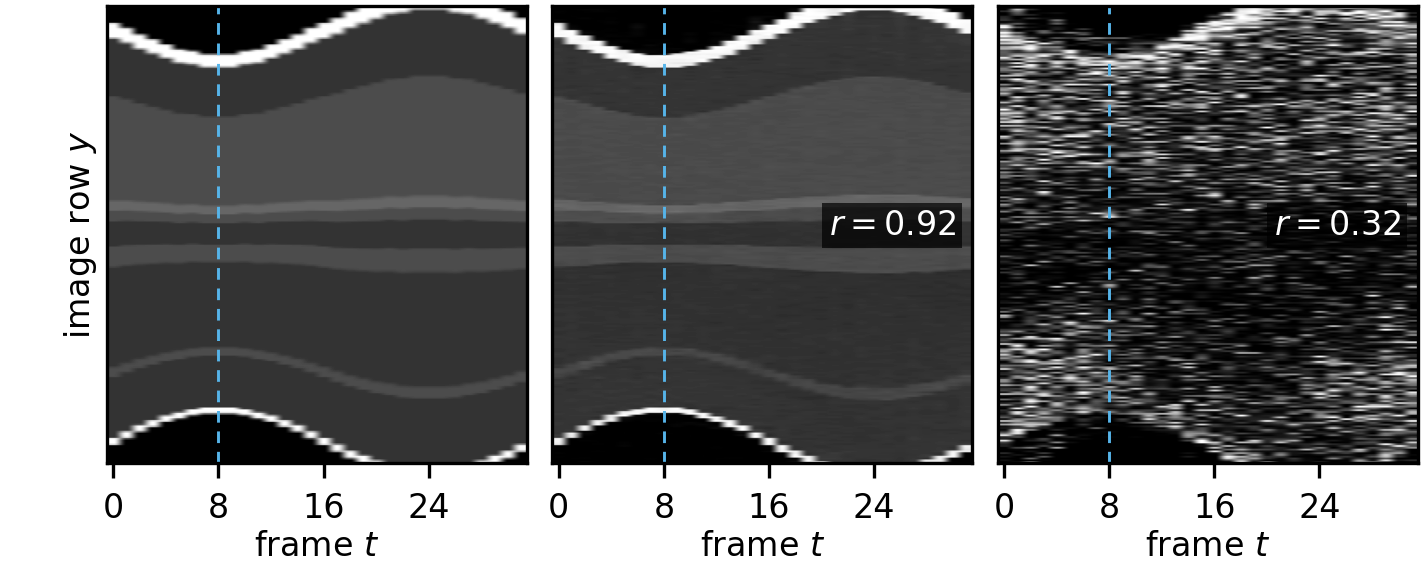}
            \caption{Space-time profile.}
            \label{fig:dds-sl-kymographs}
        \end{subfigure}
    \end{minipage}
    \hfill
    \begin{minipage}[b]{0.35\textwidth}
        \begin{subfigure}[b]{\textwidth}
            \centering
            \includegraphics[width=\textwidth]{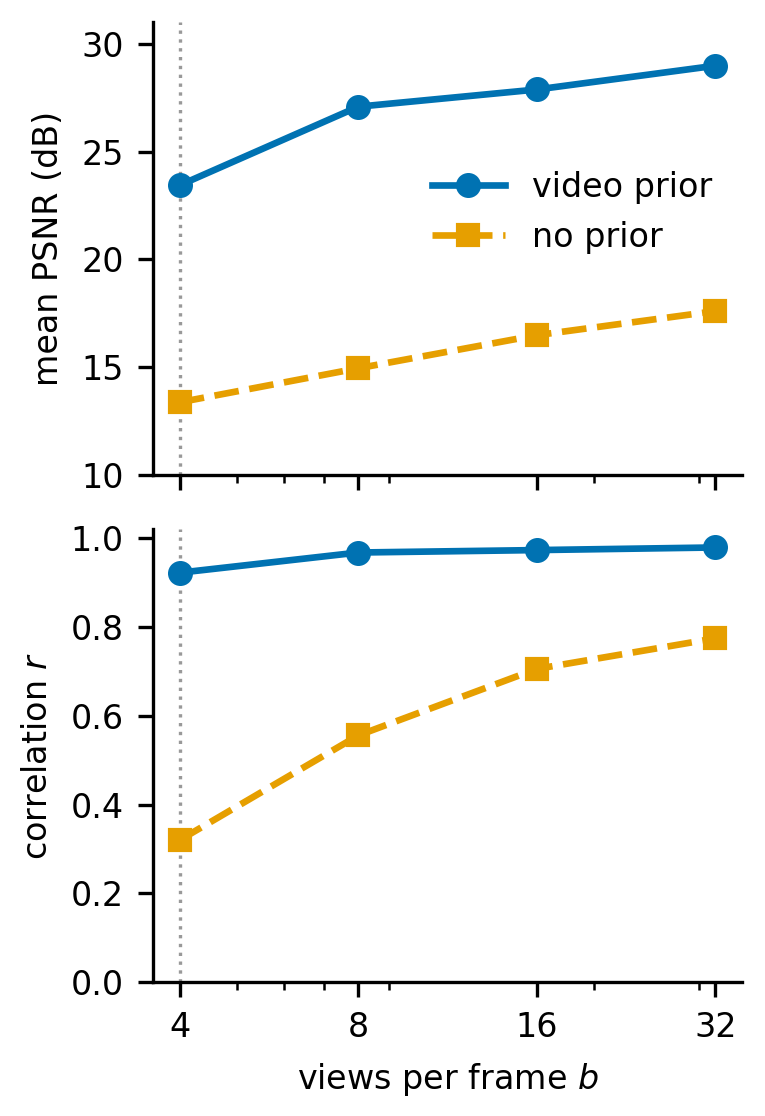}
            \caption{Number of views per frame sweep.}
            \label{fig:dds-sl-sweep}
        \end{subfigure}
    \end{minipage}
    \caption{DDS validation on the breathing Shepp-Logan phantom ($T = 32$), reconstructed with the video prior and with no prior. (a) The most contracted frame at $b = 4$ views per frame, with the mean PSNR over all frames. (b) Intensity along the column dashed in (a), image row against frame, in the column order of (a), with the correlation $r$ of the time-varying component against the ground truth. The dashed line marks the frame shown in (a). (c) Mean PSNR and $r$ against the number of views per frame $b$, spread over half a rotation.}
    \label{fig:dds-sl-validation}
\end{figure*}

Fig.~\ref{fig:dds-sl-frames} shows the most contracted frame at the sparsest setting, $b = 4$. With the video prior, the outer boundary and the inner ellipses are recovered from four views, at $23.4$~dB mean PSNR. Without the prior, the frame is confined to the octagonal support that four directions carve out and covered in the noise the sampler injects at every step ($13.4$~dB). Fig.~\ref{fig:dds-sl-kymographs} follows the motion along the marked column. The reconstruction with the prior follows the ground-truth boundary frame by frame, including the contraction at $t = 8$ and the expansion beyond the field of view at $t = 24$, with $r = 0.92$. Without the prior, the boundary appears only as a faint envelope in the noise, with $r = 0.32$. Fig.~\ref{fig:dds-sl-sweep} repeats both measures over the number of views. With the prior, $r$ stays between $0.92$ and $0.98$ from $32$ down to four views per frame, while without it $r$ falls from $0.77$ to $0.32$. Fig.~S4 in the supplementary material gives the PSNR of every frame, and Video~S3 shows all reconstructions over the breathing cycle.

\section{Conclusion}
We presented two open-source Python packages for dynamic CT. The stand-alone \texttt{tomosipo\_dynamic} is a time-aware extension of \texttt{tomosipo}. Its \texttt{DynamicOperator} rebins an acquisition, streams it in bounded memory, and distributes it across GPUs. The projectors are computed by the \texttt{ASTRA-Toolbox}, on which our package is built. \texttt{tsd\_algorithms} offers a native and unifying view of dynamic reconstruction algorithms by shaping them around abstract base classes representing algorithms, regularizers, and optimizers. Every solver consumes a \texttt{DynamicOperator} and alternates a prior update with a data update. Every step declares how far it reaches in time. Coupling frames, through a prior or an attached regularizer, then becomes a declaration rather than a rewrite of the solver loop. The library takes care of frame batching and multi-GPU execution, and supports checkpointing and, where a method keeps its per-frame state in the optimizer, changing the temporal resolution during a run.

The unifying view of \texttt{tsd\_algorithms} was derived bottom-up. We started from three representative algorithms that would normally live in separate code bases, SAMCIRT, TD-DIP, and DDS. We identified what their iterations have in common and turned it into software. The case studies exercise \texttt{tomosipo\_dynamic} on its own and the two packages together. Each algorithm goes through the same three steps. We implement it on the shared skeleton, validate it on data, and measure its scaling over multiple GPUs. In implementation, each algorithm reduces to filling a few slots of the skeleton. In validation, SAMCIRT recovers the affine motion of a simulated walnut, with/without explicit regularizers on either the motion parameters or the frames, shaping the result in the expected way. DDS follows a breathing phantom in regimes where the data alone cannot resolve the motion. TD-DIP reconstructs an experimental cone-beam acquisition, making it the first such application of the time-dependent deep image prior. A single \texttt{rebin} call swept the temporal resolution of this scan, and a held-out view per frame exposed the bin size at which frames start to average over the moving wax. The experimental data will be released alongside the framework upon acceptance. In multi-GPU scaling, the operator alone gains $1.5$ to $3.5$ times, as it streams frames through host memory so that sequences and frames larger than a GPU can still be projected. Distributing the frames changes no result, as the multi-GPU projections are bitwise identical to the single-GPU ones, including the tiled frames that exceed device memory. The 3D reconstructions of SAMCIRT and TD-DIP therefore run $3.5$ to $3.75$ times faster on four GPUs than on one. DDS on 2D slices reaches $2.7$ times, bounded by the fixed cost of projecting small slices.

The projectors of \texttt{tomosipo\_dynamic} are computed by the \texttt{ASTRA-Toolbox}, which limits the operator to the parallel-beam and cone-beam geometries that \texttt{tomosipo} supports. \texttt{tsd\_algorithms} does not share this restriction. Its solvers reach the projector only through the per-frame forward and adjoint of a \texttt{DynamicOperator} and a few queries on volume shape, time bins, and device assignment. Any projector backend implemented behind this interface therefore runs the algorithms unchanged. Moreover, the modular structure of $\texttt{tsd\_algorithms}$ extends beyond the three case studies. Variational methods that jointly estimate images and motion, latent-space optimization with pretrained generative models, separable models of spatial and temporal bases, and plug-and-play methods all fit this decomposition. Joint image and motion estimation updates frames and motion fields in alternation, coupled by a motion regularizer of windowed temporal scope. Latent-space optimization keeps a pretrained generator fixed in the prior map and updates only per-frame latent codes. Separable models update shared spatial bases from all frames together and temporal coefficients frame by frame. Plug-and-play methods in their ADMM form put a denoiser in the prior map and carry their split and dual variables across iterations as hidden states, which the hidden step advances. Implementing these families on the same skeleton is the next step toward a common benchmark for dynamic tomography, in which methods are compared under identical data handling, regularizers and hardware rather than across separate code bases. Beyond benchmarking, the framework offers a viewpoint, together with the tools for developing new algorithms. Any method whose iteration imposes the prior and the data in separate updates fits it. Within it, the temporal scope of each step can be narrowed or widened, while the backbone handles the engineering this implies.

Finally, we see our packages as a domain layer for dynamic tomography. General-purpose imaging libraries are broad along the problem axis, offering forward operators and solvers for many modalities. Our framework instead fixes one problem class and opens the method axis within it, providing a common structure in which explicit motion models, untrained networks, and pretrained priors, as well as methods yet to be developed, share one acquisition model and one solver structure. Taking a method to an experimental scan also requires structure beyond the algorithm, such as the scanner geometry, views rebinned in time, sequences larger than device memory, and long runs over several GPUs. \texttt{tomosipo\_dynamic} and \texttt{tsd\_algorithms} provide this structure, so that a method moves from simulated to experimental data without it being rebuilt.

\section*{Use of generative AI}
During the preparation of this work, the authors used Claude Opus 5.5 (Anthropic, accessed via claude.ai) to edit the text for language and clarity, and successive versions of Claude Opus (4.8, 5 and 5.5; Anthropic, via Claude Code in Visual Studio Code) as a coding assistant in developing the software. The authors reviewed and tested all generated code, reviewed and edited the text, and take full responsibility for the content of the publication.

\bibliographystyle{amsplain}   
\bibliography{ref}

\end{document}


\title[Supplementary material]{Supplementary material for TomosipoDynamic: A native and unifying algorithm development framework for realistic dynamic CT reconstruction}

\author{Ezgi Demircan-Tureyen}
\author{Xinyuan Wang}
\author{Felix Lucka}

\date{}

\maketitle

\section{SAMCIRT validation on walnut data}
\begin{figure*}[h!]
    \centering
    \includegraphics[width=\textwidth]{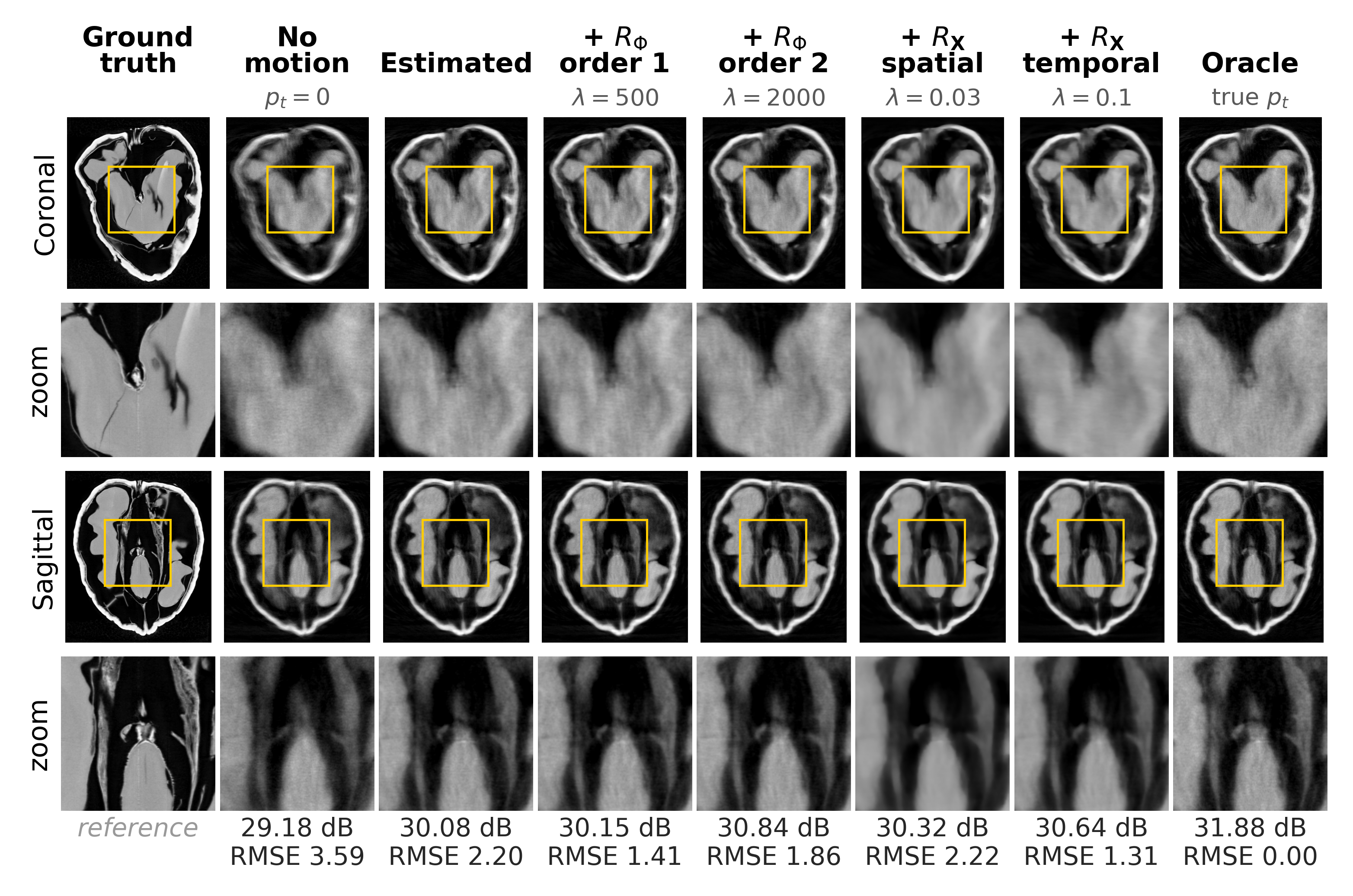}
    \caption{Coronal (top) and sagittal (bottom) central slices of the reference volumes $\mathbf{x}_0$ reconstructed in the SAMCIRT walnut validation, each with an enlargement of the marked region. The columns, gray window, PSNR and translation RMSE are those of Fig.~8 of the main paper.}
    \label{fig:mirt-walnut-recon-supp}
\end{figure*}

Fig.~\ref{fig:mirt-walnut-recon-supp} shows the coronal and sagittal central slices of the reconstructions in Fig.~8 of the main paper, with the same settings, columns, gray window and metrics.

\section{TD-DIP network and settings}
Table~\ref{tab:tddip-settings-supp} lists the generator and the optimization settings of the TD-DIP runs in the LavaLamp case study of the main paper. The TD-DIP scaling benchmark of the main paper uses the same generator.

\begin{table}[tbp]
    \centering
    \small
    \caption{Generator and optimization settings of the TD-DIP LavaLamp runs.}
    \label{tab:tddip-settings-supp}
    \begin{tabular}{@{}lp{0.66\textwidth}@{}}
        \toprule
        Latent codes $\mathbf{z}_t$ & $64$ entries each, evenly spaced on the straight line between two endpoints drawn from a standard normal distribution (seed $0$), fixed during the run \\
        Mapping network & Linear $64 \to 512$, LeakyReLU, Linear $512 \to 512$, reshaped into one $8^3$ volume with a single channel \\
        Decoder & $3^3$ convolution to $4$ channels and a second $3^3$ convolution at $8^3$, then five stages of trilinear upsampling by $2$ each followed by two $3^3$ convolutions with $4$ channels, and a final $3^3$ convolution to one channel. LeakyReLU with slope $0.01$ after every convolution except the last, no normalization, no bias \\
        Output frame & $256^3$ voxels over the $50 \times 60 \times 60$~mm field of view \\
        Trainable parameters & $300{,}904$ ($295{,}936$ in the mapping network, $4{,}968$ in the decoder) \\
        Optimizer & Adam with learning rate $10^{-4}$ and the PyTorch default moment parameters \\
        Iterations & $1000$, with all $T$ frames in every iteration \\
        \bottomrule
    \end{tabular}
\end{table}

\section{LavaLamp video}
Video~S1 (file \texttt{Video\_S1\_lavalamp.mp4}) is the recording of the LavaLamp experiment over the $14.4$~s window reconstructed in the LavaLamp case study of the main paper, views $14110$ to $14469$ of the scan. It was synchronized with the scan by matching the height of the wax over time in the views against the video. The video runs at about $30$ frames per second, so one video frame lasts about $33$~ms against $40.1$~ms per view, and the synchronization is accurate to about $0.3$~s. Main paper shows some frames of it next to the reconstruction.

\section{LavaLamp reconstruction video}
Video~S2 (file \texttt{Video\_S2\_lavalamp\_reconstruction.mp4}) shows Video~S1, cropped to the reconstructed region, next to the TD-DIP reconstructions for $b \in \{1, 5, 20, 60, 180\}$. Each panel shows the reconstructed frame that contains the current instant, summed inside the glass along the line of sight of the video camera, in reversed gray with one gray window for all panels, at $128^3$ voxels. The glass filled with liquid magnifies the wax sideways in the video only. With large bins, a panel holds one frame while the wax moves on in the video.

\section{LavaLamp horizontal slices}
\begin{figure*}[h!]
    \centering
    \includegraphics[width=\textwidth]{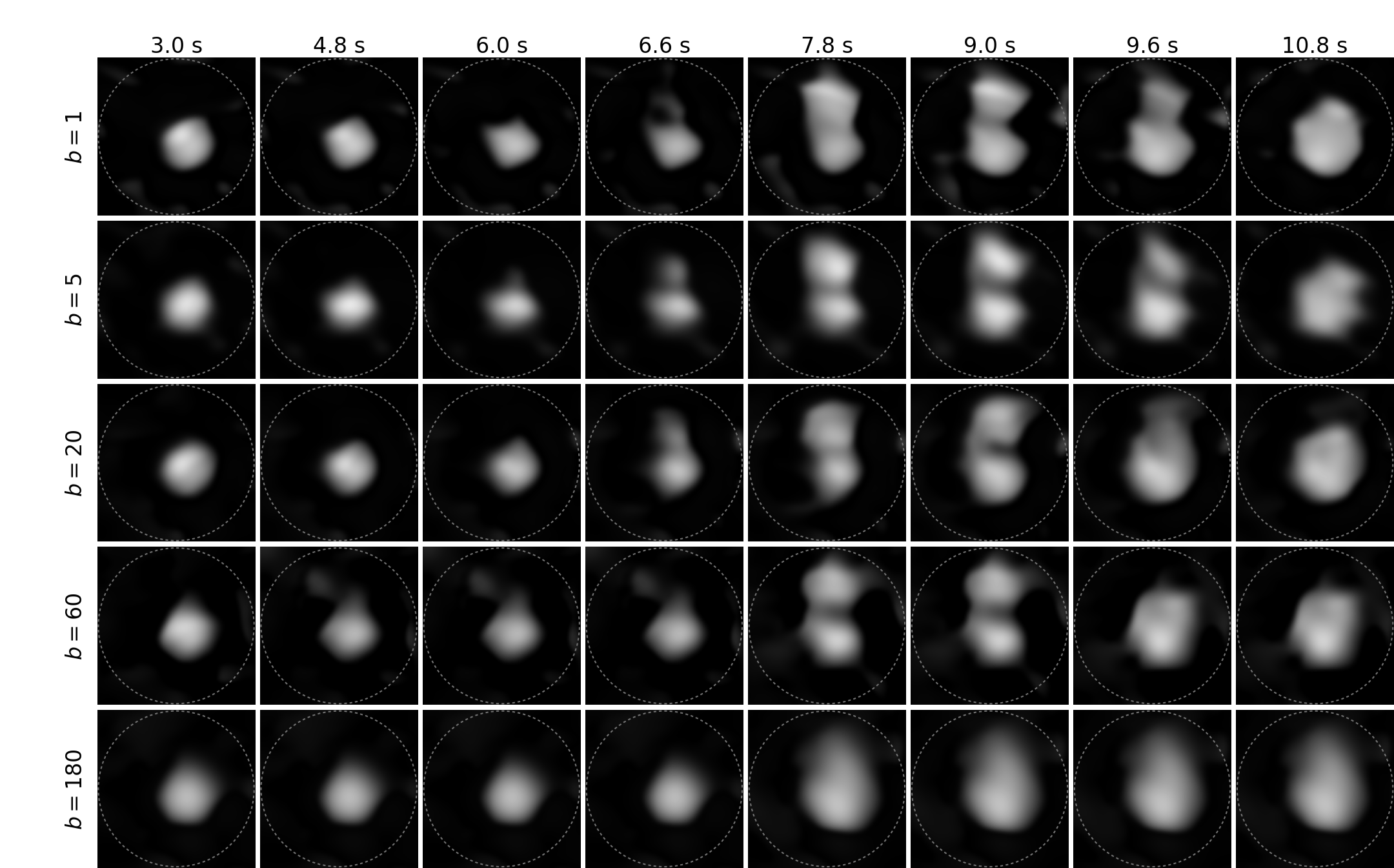}
    \caption{Horizontal slices of the LavaLamp reconstructions for each bin size $b$, in the plane of the dashed line in Fig.~13(c) of the main paper, labeled with the start of each $0.2$~s frame of Fig.~13(d). The dashed circle is the inner wall of the glass.}
    \label{fig:tddip-lava-axial-supp}
\end{figure*}

Fig.~\ref{fig:tddip-lava-axial-supp} shows the TD-DIP reconstructions for all bin sizes in the horizontal plane of Fig.~13(c) of the main paper, at the instants of Fig.~13(d). The slices stay in the frame of the lamp, so they do not turn with the sample stage, and they share the gray scale of Fig.~13(c). They are taken from the $128^3$ frames of Video~S2. With large bins, one frame covers several instants, $2.4$~s at $b = 60$ and $7.2$~s at $b = 180$. From $6.6$~s on, a second lobe appears in the plane. The two lobes stay apart up to $b = 60$ and merge into one at $b = 180$.

\section{DDS training data}
\begin{figure*}[h!]
    \centering
    \includegraphics[width=\textwidth]{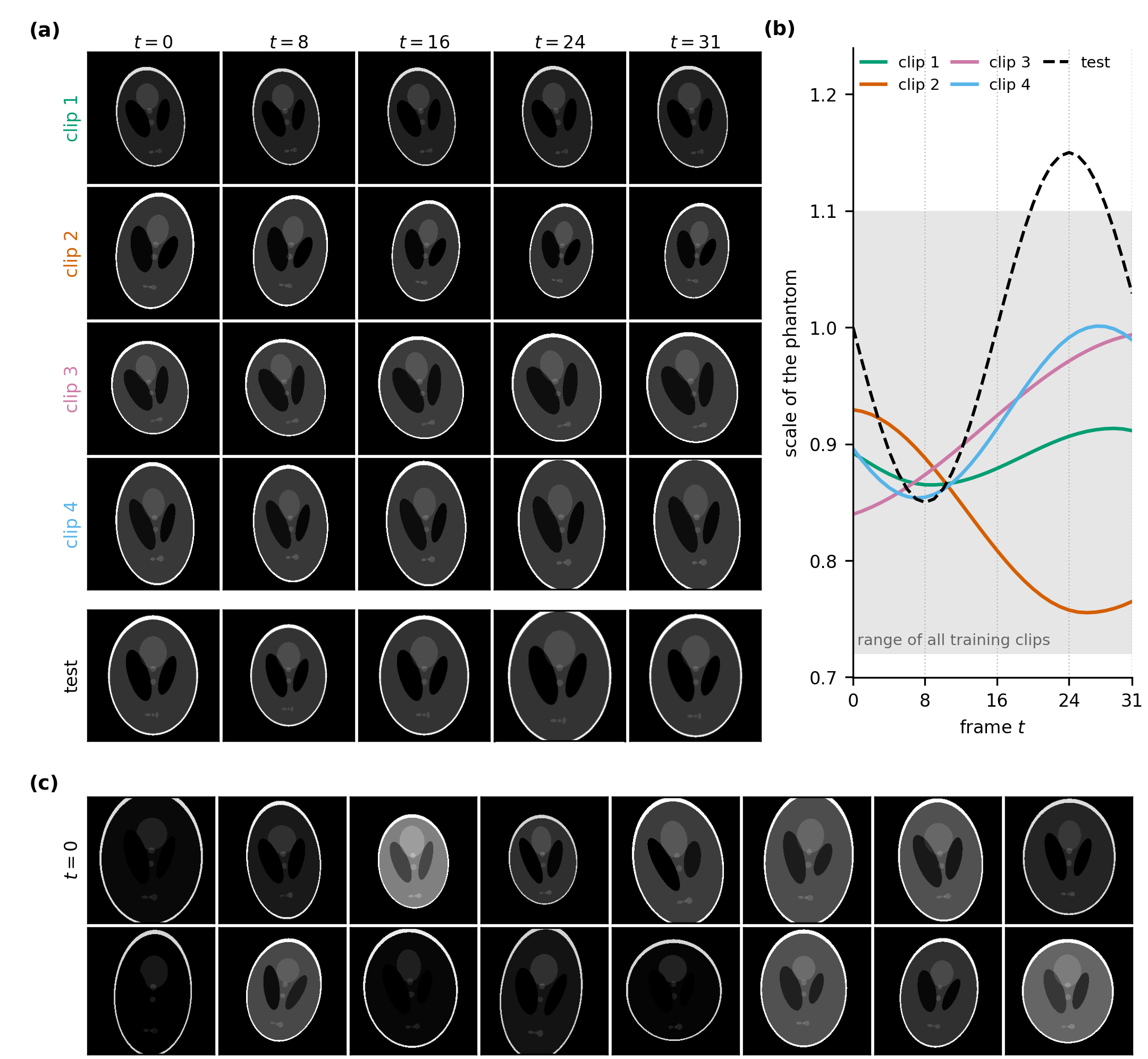}
    \caption{Training data of the video prior. (a) Four clips drawn at random from the training set and the test sequence of the DDS validation, at five of their $32$ frames. (b) Scale of the phantom over the frames for the same clips, relative to the modified Shepp-Logan phantom. The gray band is the range of scales the training set can contain. (c) First frames of $16$ further clips drawn at random from the training set.}
    \label{fig:dds-training-clips-supp}
\end{figure*}

Fig.~\ref{fig:dds-training-clips-supp} shows four clips drawn at random from the training set next to the test sequence. Each training clip has its own anatomy, pose and breathing pattern. Within a clip only the scale changes over the frames, while the anatomy and the pose differ between clips, as the first frames of $16$ further clips in (c) show. The gray level inside the skull varies most, because it is the difference of two ellipse intensities that are scaled independently. The test sequence starts from the standard phantom and expands beyond the largest scale of any training clip around $t = 24$.

\section{DDS reconstructions per frame}
\begin{figure*}[h!]
    \centering
    \includegraphics[width=\textwidth]{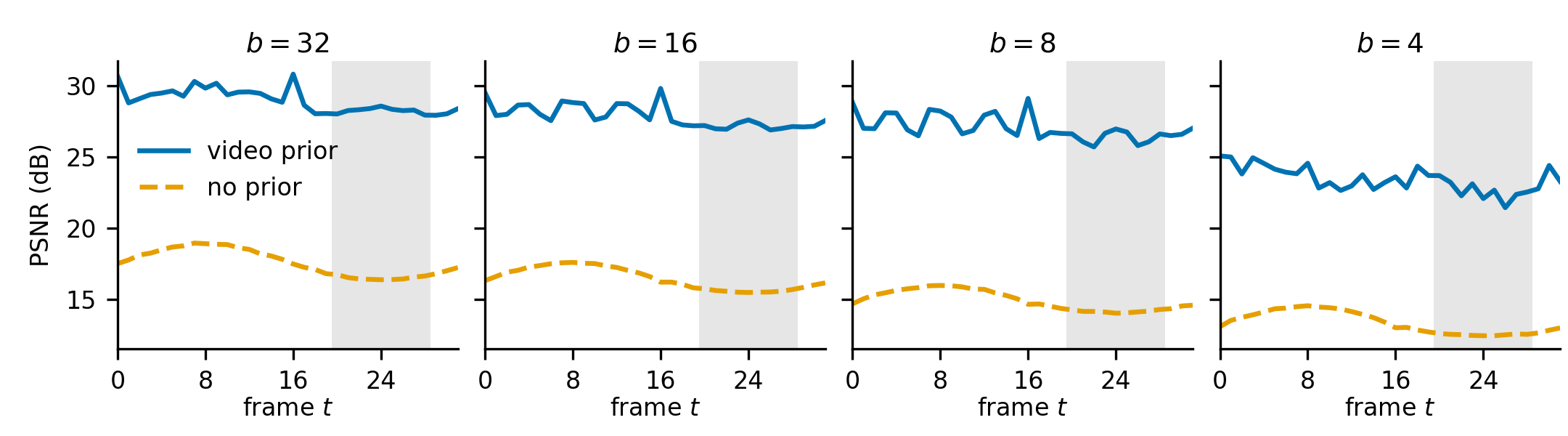}
    \caption{PSNR of every frame of the DDS reconstructions of the breathing Shepp-Logan phantom, with the video prior and with no prior, for $b$ views per frame.}
    \label{fig:dds-psnr-frames-supp}
\end{figure*}

Fig.~\ref{fig:dds-psnr-frames-supp} gives the PSNR of every frame for the reconstructions in Fig.~16 of the main paper, for all numbers of views per frame $b$. With the video prior, PSNR is higher than without it in every frame. Both dip by about $1$~dB around $t = 24$, where the phantom is largest and its boundary leaves the field of view, slightly beyond the scales of the training clips.

Video~S3 (file \texttt{Video\_S3\_dds\_breathing.mp4}) shows the ground truth and the reconstructions with and without the video prior for every $b$, frame by frame at four frames per second, twice through the $32$ frames. All panels share the gray window of Fig.~16 of the main paper.

